\documentclass[%
 reprint,
 amsmath,amssymb,
 aps,
 pre,
]{revtex4-2}

\usepackage{graphicx}% Include figure files
\usepackage{bm}% bold math
\usepackage{amsthm}%
\usepackage{xcolor}%
\usepackage{microtype}
\usepackage{hyperref}
\hypersetup{colorlinks=true, linkcolor=blue, citecolor=blue, urlcolor=blue}

\newtheorem{theorem}{Theorem}
\newtheorem{lemma}{Lemma}
\newtheorem{corollary}{Corollary}
\newtheorem{remark}{Remark}
\theoremstyle{definition}
\newtheorem{definition}{Definition}

\newcommand{\bpi}{\boldsymbol{\pi}}
\newcommand{\ip}[2]{\langle #1,#2\rangle}
\newcommand{\nrm}[1]{\lVert #1\rVert}
\newcommand{\vb}[1]{\mathbf{#1}}
\newcommand{\bb}{\beta_b}
\newcommand{\sP}{\mathsf{P}}% statement P in the proofs
\newcommand{\sQ}{\mathsf{Q}}% statement Q in the proofs
\newcommand{\pfhead}[1]{\par\smallskip\noindent\textbf{\boldmath #1}\enspace\ignorespaces}% heading inside a proof
\makeatletter\AtBeginDocument{\@beginparpenalty=10000}\makeatother% no page break between a heading and its list

\begin{document}
\preprint{APS/123-QED}

\title{Necessary and sufficient condition for the Markovian Mpemba effect in three-state systems from an induced distance metric}

\author{Umashankar Pardhi}
\email{d23020@students.iitmandi.ac.in}
\affiliation{%
	School of Physical Sciences, Indian Institute of Technology Mandi, Mandi 175005, India
}%

\date{\today}

\begin{abstract}
The Mpemba effect is a counterintuitive phenomenon in which, two systems prepared in equilibrium at different temperatures and quenched to the same bath temperature, the system initially farther from the bath temperature reaches equilibrium first.
For continuous-time Markov chains, necessary and sufficient conditions for this effect in three-state systems have recently been obtained by combining the asymptotic behavior criterion of Lu and Raz [PNAS, 2017, 114, 5083–5088] with a geometric analysis on the probability simplex.
In this paper, we derive the necessary and sufficient condition for the Markovian Mpemba effect in a three-state system with detailed balance by using a true distance metric, namely the distance induced by the inner product of the weighted Hilbert space in which the transition-rate matrix is Hermitian.
Because the eigenvectors of the transition-rate matrix are orthogonal in this space, the squared distance from equilibrium is an exact sum of two exponentials for all times.
Using this structure, we show that the distance curves of two initial temperatures cross at most once and give the crossover time in closed form.
We further show that the overlap of the initial state with the slowest mode has at most one critical point as a function of temperature, which is always a strict extremum.
This gives the necessary and sufficient condition without invoking the Lu--Raz criterion or a separate saddle-point argument.
In addition, the condition decides whether the effect is direct or inverse, and it shows that a three-state system can never exhibit both.
\end{abstract}

\maketitle

%%%%%%%%%%%%%%
\section{Introduction}
When we cool water in a quasi-static way, then the relatively hot water sample takes more time than the warm sample when both samples are cooled to the same temperature. In this case Newton's law of cooling is applicable, but when we quench water samples, then the law does not hold, which resulted in the discovery of a counterintuitive phenomenon in the late 1960s~\cite{mpemba}, termed the Mpemba effect. Later, it is found that this phenomenon is not specific to water; it is generic, and its presence is found in a wide range of systems, e.g., polylactides \cite{polylactides}, clathrate hydrates \cite{clathratehydrates}, colloidal systems \cite{avinash,Kumar2022} and more, which are discussed in the review articles~\cite{teza, naturereview}.

In this article, we consider a system connected to a heat bath whose dynamics is given by the master equation of a continuous-time Markov chain. When the chain satisfies detailed balance, the transition-rate matrix is Hermitian in a weighted inner product space, and this inner product induces a true distance metric, which satisfies the triangle inequality.
The triangle inequality guarantees that the direct path between any two vectors is never longer than any detour through a third, in other words true distance metric gives shortest path between any two vectors in weighted inner product space. 

Mpemba effect is fundamentally a statement about which system reaches a small neighborhood of equilibrium first, and the size of this neighborhood is measured by a distance function. Without a true distance metric (i.e., without the triangle inequality), the notion of ``neighborhood'' is not well-defined; one cannot say how close is close enough. The true distance metric define neighborhood in mathematically rigorous way due to metric space structure of weighted inner product space which contains solutions of master equation. Though earlier studies of the Markovian Mpemba effect~\cite{luraz, avinash, apurbasingle, isha}, specific distance functions which do not satisfy the triangle inequality, which we will call 'pseudo-distance functions', such as the Kullback--Leibler divergence and the total variation distance, are used to quantify the effect.
Also for discrete state-space Markovian systems, different conditions for the presence of the Mpemba effect are given in~\cite{mindex, necessaryconditions}, and an upper bound on the crossover time valid for all monotone distance functions is given by the thermomajorization Mpemba effect~\cite{mazo}. Recently, Gelbwaser-Klimovsky~\cite{gelbwaser} has obtained necessary and sufficient conditions for the Markovian Mpemba effect in three-level systems. That derivation rests on three ingredients: the Lu--Raz criterion~\cite{luraz}, which relates the effect to a non-monotonic overlap of the initial state with the slowest relaxation mode; the result of Ref.~\cite{necessaryconditions} that an extremum point of this overlap corresponds to the fast eigenvector being parallel to a tangent of the quasistatic locus; and a separate argument excluding saddle points. Since the Lu--Raz criterion relies on the long-time asymptotic behavior (\(t\to\infty\)) of the solution to the master equation~\eqref{eq:master}, its applicability to the study of the Markovian Mpemba effect is seemingly restricted to the long-time regime. Consequently, it does not directly capture the possibility of the Mpemba effect occurring at short times.

In this paper, we establish a necessary and sufficient condition for the occurrence of the Markovian Mpemba effect in a three-state system, based on the induced distance metric. Our approach relies solely on the geometric structure of the weighted Hilbert space and elementary properties of exponential sums, without recourse to the Lu--Raz criterion. The main results are the following:
\begin{enumerate}
    \item The distance curves of two initial temperatures cross at most once, and the crossover time is given in closed form [Lemma~\ref{lem:crossing}].
    \item The overlap of the initial state with the slowest mode has at most one critical point as a function of temperature, and it is always a strict extremum [Lemma~\ref{lem:critical}].
    \item The Mpemba effect is present if and only if the two non-zero eigenvalues are distinct and this critical point lies on the admissible side of the bath temperature; the side decides whether the effect is direct or inverse [Theorem~\ref{thm:main}].
    \item A three-state system cannot exhibit both the direct and the inverse Mpemba effect for the same transition rates [Corollary~\ref{cor:coexist}].
    \item Geometrically, the condition takes the form of an explicit range for the slope of the fast eigenvector, thereby refining the previously established condition in Ref.~\cite{gelbwaser} [Theorem~\ref{thm:slope}].
\end{enumerate}

The manuscript is organised as follows. In Sec.~\ref{sec:setup}, we will discuss the continuous-time Markov chain and the corresponding weighted inner product space. In Sec.~\ref{sec:metric}, we will discuss the induced distance metric and define the Mpemba effect. In Sec.~\ref{sec:result}, we will derive the necessary and sufficient condition for a three-state system. In Sec.~\ref{sec:example}, we will illustrate the result with an example. In Sec.~\ref{sec:discussion}, we will discuss the scope of the result, and in Sec.~\ref{sec:conclusion}, we will give the conclusion.

%%%%%%%%%%%%%%
\section{Setup and theory}\label{sec:setup}
We consider a system which is described by a continuous-time, discrete state-space Markov stochastic process (a continuous-time Markov chain). This chain is time-homogeneous, ergodic, and satisfies detailed balance. Such a chain relaxes to a unique stationary probability distribution, the equilibrium distribution \cite{Lefebvre2007, Norris1997}.
At time $t$, the probability to find the system in state $i$ is denoted by $p_i(t)$, and the system is characterised by the probability distribution vector $\vb{p}(t) = \left(p_1(t),\ldots,p_n(t)\right)^{\top}$.
The system coupled to a bath at temperature $T_b$ evolves according to the master equation~\cite{luraz}
\begin{equation}\label{eq:master}
    \dot{\vb{p}}(t) = R\,\vb{p}(t),
\end{equation}
where $R_{ij}\geq 0$ ($i\neq j$) is the rate of transition from state $j$ to state $i$, and the diagonal elements are $R_{ii}=-\sum_{k\neq i}R_{ki}$. We use the parametrisation~\cite{luraz}% are fixed by conservation of normalisation, $\sum_i p_i(t)=1$. A convenient parametrisation is~\cite{luraz}
\begin{equation}\label{eq:R_def}
    R_{ij} = \Gamma\, e^{-(B_{ij}-E_j)/k_B T_b}, \qquad i\neq j,
\end{equation}
where $E_j$ is the energy of state $j$, $B_{ij}=B_{ji}$ is the energy barrier between states $i$ and $j$, and $\Gamma$ is a constant rate. The rates satisfy the detailed balance condition
\begin{equation}\label{eq:detailed_balance}
    R_{ij}\,\pi_j = R_{ji}\,\pi_i \qquad \forall\, i,j,
\end{equation}
with the Boltzmann distribution
\begin{equation}\label{eq:boltzmann}
    \pi_i = \frac{e^{-E_i/k_B T_b}}{Z(T_b)}, \qquad Z(T) = \sum_{j} e^{-E_j/k_B T}.
\end{equation}
The results of this paper use only the detailed balance condition~\eqref{eq:detailed_balance}, not the particular form~\eqref{eq:R_def}.

We consider the inner product space $W=\mathbb{R}^n$ with the weighted inner product
\begin{equation}\label{eq:ip}
    \ip{\vb{u}}{\vb{v}} = \sum_{i=1}^{n}\frac{u_i\,v_i}{\pi_i}, \qquad \nrm{\vb{u}}=\sqrt{\ip{\vb{u}}{\vb{u}}}.
\end{equation}
In $W$, the transition-rate matrix $R$ has the following properties, which are proved in Appendix~\ref{appendix:R}:
\begin{itemize}
    \item $R$ is self-adjoint in $W$, i.e., $\ip{R\vb{u}}{\vb{v}}=\ip{\vb{u}}{R\vb{v}}$.
    \item $R$ is negative semi-definite in $W$.
    \item $\bpi$ is the eigenvector of $R$ with eigenvalue zero.
\end{itemize}
Since $R$ is self-adjoint in $W$, it has real eigenvalues and orthogonal eigenvectors \cite{Axler2024Operators}. Also, \(R\) is negative semi-definite, so eigenvalues will be non-positive and ordered as $0=\lambda_1>\lambda_2\geq\lambda_3\geq\cdots\geq\lambda_n$, and its eigenvectors $\vb{v}_1,\vb{v}_2,\ldots,\vb{v}_n$ can be chosen orthonormal in $W$.
Since
\begin{equation*}
    \ip{\bpi}{\bpi} \;=\; \sum_i\frac{\pi_i\,\pi_i}{\pi_i} \;=\; \sum_i\pi_i \;=\; 1 ,
\end{equation*}
so \(\vb{v}_1=\bpi\).
For $k\geq2$, orthogonality to $\vb v_1$ gives
\begin{equation}\label{eq:sumvk}
    0 \;=\; \ip{\vb v_k}{\bpi} \;=\; \sum_i\frac{(v_k)_i\,\pi_i}{\pi_i} \;=\; \sum_i (v_k)_i ,
    \qquad k\geq2 .
\end{equation}
The eigenvectors $\vb{v}_2,\ldots,\vb{v}_n$ span the hyperplane in \(W\)
\begin{equation}\label{eq:hyperplane}
    \mathcal{T}=\Bigl\{\vb{u}\in W:\ \textstyle\sum_i u_i=0\Bigr\}.
\end{equation}
Since for any probability vector $\vb{p}$, \(\sum_i p_i =1\) so \(\mathcal{T}\) contains $\vb{p}-\bpi$ for every probability vector $\vb{p}$.

%%%%%%%%%%%%%%
\section{Distance metric and the Mpemba effect}\label{sec:metric}
In this section, we will discuss the distance metric which will be used to quantify the Mpemba effect and give its spectral form.

\subsection{Induced distance metric}
The norm of an inner product space is induced by the inner product, and the norm in turn induces the metric $d(\vb{u},\vb{v})=\nrm{\vb{u}-\vb{v}}$. We define the distance of the instantaneous probability distribution from equilibrium as
\begin{equation}\label{eq:metric}
    d\bigl(\vb{p}(t),\bpi\bigr) = \nrm{\vb{p}(t)-\bpi} = \left(\sum_{i}\frac{\bigl(p_i(t)-\pi_i\bigr)^2}{\pi_i}\right)^{1/2}.
\end{equation}
This distance has the following properties:
\begin{enumerate}
    \item It is a continuous, non-negative, convex function of $\vb{p}(t)$.
    \item $d=0$ if and only if $\vb{p}(t)=\bpi$.
    \item It satisfies the triangle inequality.
    \item It is monotonically non-increasing with time $t$.
    \item It is monotonic with temperature.
\end{enumerate}
The first three properties follow from the properties of a norm \cite{kumaresan2013topology}. Property 4 is proved in Appendix~\ref{app:time}. Property 5 is proved for temperatures on both sides of $T_b$, in Appendix~\ref{app:temp}.

It is convenient to also use the squared distance
\begin{equation}\label{eq:Dsq}
    D(t) = d\bigl(\vb{p}(t),\bpi\bigr)^2 .
\end{equation}
Since $d\geq 0$, two distance curves cross at a time $t^\ast$ if and only if the corresponding squared-distance curves cross at the same $t^\ast$.

\subsection{Spectral form of the distance}
We write $\beta=1/k_BT$ and $\bb=1/k_BT_b$. Let the system be initially in equilibrium at temperature $T$, i.e., $\vb{p}(0)=\vb{p}(\beta)$ with
\begin{equation}\label{eq:thermal}
    p_i(\beta) = \frac{e^{-\beta E_i}}{Z(\beta)}, \qquad Z(\beta)=\sum_{j}e^{-\beta E_j}.
\end{equation}
The curve $\beta\mapsto\vb{p}(\beta)$ in the probability simplex is called the \emph{quasistatic locus} \cite{luraz}. Expanding the initial deviation in the eigenvectors of $R$,
\begin{equation}\label{eq:expansion}
    \vb{p}(\beta)-\bpi = \sum_{k=2}^{n} b_k(\beta)\,\vb{v}_k ,
\end{equation}
where the overlaps $b_k(\beta)$ are given by
\begin{equation}\label{eq:overlaps}
    b_k(\beta)=\ip{\vb{v}_k}{\vb{p}(\beta)-\bpi}=\sum_{i} c^{(k)}_i\,p_i(\beta), \quad c^{(k)}_i=\frac{(v_k)_i}{\pi_i}.
\end{equation}
The detailed calculation of Eqs.~\eqref{eq:expansion} and \eqref{eq:overlaps}, and of these properties, is given in Appendix~\ref{app:spectral}.
%In the last step we have used $\sum_i (v_k)_i = 0$ for $k\geq2$. 
%The vector $\vb{c}^{(k)}$ is the left eigenvector of $R$ with eigenvalue $\lambda_k$. Its components are not all equal; otherwise $\vb{v}_k$ would be proportional to $\bpi$, which is not in $\mathcal{T}$. Note also that $b_k(\bb)=0$. 

The solution of Eq.~\eqref{eq:master} is $\vb{p}(t)=\bpi+\sum_{k\geq2}b_k(\beta)\,e^{\lambda_k t}\,\vb{v}_k$. Since the eigenvectors are orthonormal in $W$, all cross terms vanish and the squared distance is
\begin{equation}\label{eq:Dt}
    D(\beta,t) = \sum_{k=2}^{n} b_k^2(\beta)\,e^{2\lambda_k t}.
\end{equation}
The detailed derivation of Eq.~\eqref{eq:Dt} is given in Appendix~\ref{app:spec-time}. Equation~\eqref{eq:Dt} is exact for all $t\geq 0$; no long-time approximation is involved. This is the main advantage of the induced distance metric over pseudo-distance functions, for which such a decomposition is not available.

\subsection{Definition of the Mpemba effect}
Let $S_{\rm dir}=(0,\bb)$ and $S_{\rm inv}=(\bb,\infty)$ denote the admissible initial inverse temperatures hotter and colder than the bath, respectively.

\begin{definition}\label{def:mpemba}
Let $S\in\{S_{\rm dir},S_{\rm inv}\}$. The system exhibits the Markovian Mpemba effect on $S$ (direct for $S_{\rm dir}$, inverse for $S_{\rm inv}$) if there exist $\beta_n,\beta_f\in S$ with $|\beta_f-\bb|>|\beta_n-\bb|$ and a time $t>0$ such that
\begin{equation}\label{eq:defmpemba}
    d\bigl(\vb{p}_{f}(t),\bpi\bigr) < d\bigl(\vb{p}_{n}(t),\bpi\bigr),
\end{equation}
where $\vb{p}_{f}(t)$ and $\vb{p}_{n}(t)$ are the solutions of Eq.~\eqref{eq:master} with initial conditions $\vb{p}(\beta_f)$ and $\vb{p}(\beta_n)$, respectively.
\end{definition}
For the direct effect, $\beta_f$ and $\beta_n$ correspond to the hot and warm temperatures $T_h>T_w>T_b$; for the inverse effect, they correspond to the cold and cool temperatures $T_c<T_{c'}<T_b$.

%%%%%%%%%%%%%%
\section{Three-state system}\label{sec:result}
From now on, we consider a non-degenerate three-state system with energies $E_1<E_2<E_3$, for which we will derive the necessary and sufficient condition. We denote the energy gaps and their ratio by
\begin{equation}\label{eq:gaps}
    \Delta_{21}=E_2-E_1>0,\quad \Delta_{32}=E_3-E_2>0,\quad r=\frac{\Delta_{32}}{\Delta_{21}} .
\end{equation}

\subsection{At most one crossing}
\begin{lemma}\label{lem:crossing}
Let $\beta_n,\beta_f$ be as in Definition~\ref{def:mpemba}. Then inequality~\eqref{eq:defmpemba} holds for some $t>0$ if and only if
\begin{equation}\label{eq:crosscond}
    \lambda_2\neq\lambda_3\qquad\text{and}\qquad b_2^2(\beta_f)<b_2^2(\beta_n).
\end{equation}
In that case, the two distance curves cross exactly once, at
\begin{equation}\label{eq:tstar}
    t^\ast=\frac{1}{2(\lambda_2-\lambda_3)}\ln\!\left(-\frac{\gamma}{\alpha}\right)>0,
\end{equation}
where
\begin{equation}\label{eq:alphagamma}
    \alpha=b_2^2(\beta_f)-b_2^2(\beta_n),\qquad
    \gamma=b_3^2(\beta_f)-b_3^2(\beta_n),
\end{equation}
and inequality~\eqref{eq:defmpemba} holds for every $t>t^\ast$.
\end{lemma}

The detailed proof is given in Appendix~\ref{app:pf-crossing}.

Lemma~\ref{lem:crossing} reduces the Mpemba effect to a property of the single function $b_2(\beta)$: the system initially farther from equilibrium must have the smaller overlap with the slow eigenvector. For the induced distance metric, this statement holds at all finite times, not only asymptotically.

\subsection{At most one critical point}

\begin{lemma}\label{lem:critical}
Let $\vb{c}\in\mathbb{R}^3$ have components that are not all equal, and let $f_{\vb c}(\beta)=\sum_i c_i\,p_i(\beta)$. Then $f_{\vb c}'$ has at most one zero on $\mathbb{R}$, and at such a zero $f_{\vb c}'$ changes sign. Hence $f_{\vb c}$ has at most one critical point, and it is a strict local extremum.
\end{lemma}

The detailed proof is given in Appendix~\ref{app:pf-critical}. By Eq.~\eqref{eq:overlaps}, $b_2=f_{\vb c}$ with $\vb c=\vb c^{(2)}$, so $b_2(\beta)$ has at most one critical point, and it can never be a saddle point. Lemma~\ref{lem:critical} also gives a property of the quasistatic locus itself.

\begin{corollary}\label{cor:tangent}
The tangent direction of the quasistatic locus, $\vb{p}'(\beta)\in\mathcal T$, is parallel to a given non-zero $\vb{u}\in\mathcal T$ for at most one $\beta\in\mathbb R$.
\end{corollary}

The detailed proof is given in Appendix~\ref{app:pf-tangent}.

\subsection{Necessary and sufficient condition}

\begin{theorem}\label{thm:main}
Let $\beta_{\ast}$ denote the zero of $b_2'$ on $\mathbb{R}$, if it exists. For the induced distance metric~\eqref{eq:metric},
\begin{align}
  \text{direct effect} &\iff \lambda_2\neq\lambda_3\ \text{ and }\ 0<\beta_{\ast}<\bb, \label{eq:thm-dir}\\
  \text{inverse effect} &\iff \lambda_2\neq\lambda_3\ \text{ and }\ \beta_{\ast}>\bb. \label{eq:thm-inv}
\end{align}
\end{theorem}

The detailed proof is given in Appendix~\ref{app:pf-main}.

The proof also shows which pairs of temperatures exhibit the effect. For example, in the direct case, $|b_2|$ decreases strictly as $T$ increases above $T_{\ast}=1/k_B\beta_{\ast}$, until $b_2$ vanishes (if it does). Hence any pair with $T_{\ast}\leq T_w<T_h$ such that $b_2$ does not vanish on $[T_w,T_h]$ satisfies Eq.~\eqref{eq:crosscond}.

\begin{corollary}\label{cor:coexist}
For given transition rates, a three-state system exhibits at most one of the direct and inverse Markovian Mpemba effects.
\end{corollary}

The detailed proof is given in Appendix~\ref{app:pf-coexist}.

\subsection{Geometric form of the condition}
Since $\vb{p}'(\beta)\in\mathcal T=\mathrm{span}\{\vb v_2,\vb v_3\}$ and $\vb v_2,\vb v_3$ are orthonormal,
\begin{equation}\label{eq:Pprime}
    \vb{p}'(\beta)=b_2'(\beta)\,\vb v_2+b_3'(\beta)\,\vb v_3,\qquad b_2'(\beta)=\ip{\vb v_2}{\vb p'(\beta)}.
\end{equation}
Hence
\begin{equation}\label{eq:tangency}
    b_2'(\beta_{\ast})=0\iff \vb p'(\beta_{\ast})\parallel\vb v_3 ,
\end{equation}
i.e., the fast eigenvector is parallel to the tangent of the quasistatic locus at $\beta_{\ast}$. Theorem~\ref{thm:main} therefore says that the Mpemba effect is present if and only if $\lambda_2\neq\lambda_3$ and the fast eigenvector is parallel to the tangent of the quasistatic locus at some admissible $\beta_{\ast}\neq\bb$; the side of $\bb$ on which $\beta_{\ast}$ lies decides whether the effect is direct or inverse. This is the condition of Ref.~\cite{gelbwaser}, which we have now obtained without the Lu--Raz criterion.

To write this condition explicitly, we map probability vectors to the plane of the equilateral triangle (the probability simplex) by~\cite{gelbwaser}
\begin{equation}\label{eq:coords}
    x=\frac{p_2-p_1}{\sqrt2},\qquad y=\frac{3p_3-1}{\sqrt6},
\end{equation}
and, for $\vb u\in\mathcal T$, we define the slope
\begin{equation}\label{eq:slope}
    \sigma(\vb u)=\frac{u_y}{u_x}=\frac{\sqrt3\,u_3}{u_2-u_1}.
\end{equation}
Let $s(\beta)=\sigma\bigl(\vb p'(\beta)\bigr)$ be the slope of the tangent to the quasistatic locus, where $p_i'(\beta)=p_i(\beta)\bigl(\langle E\rangle_\beta-E_i\bigr)$.

\begin{lemma}\label{lem:slope}
On $[0,\infty)$, $s(\beta)$ is continuous, positive, and strictly decreasing, with
\begin{equation}\label{eq:slopelimits}
    s(0)=\frac{1+2r}{\sqrt3},\qquad \lim_{\beta\to\infty}s(\beta)=0.
\end{equation}
\end{lemma}

The detailed proof is given in Appendix~\ref{app:pf-slope}.

Combining Eq.~\eqref{eq:tangency}, Theorem~\ref{thm:main}, and Lemma~\ref{lem:slope}, we obtain the explicit criterion; the detailed proof is given in Appendix~\ref{app:pf-slopethm}.

\begin{theorem}\label{thm:slope}
Let $\lambda_2\neq\lambda_3$, and let the admissible initial temperatures be positive. Then, for the induced distance metric~\eqref{eq:metric},
\begin{align}
  \text{direct effect}&\iff s(\bb)<\sigma(\vb v_3)<\frac{1+2r}{\sqrt3}, \label{eq:slope-dir}\\
  \text{inverse effect}&\iff 0<\sigma(\vb v_3)<s(\bb). \label{eq:slope-inv}
\end{align}
In particular, the Markovian Mpemba effect (of either type) is present if and only if
\begin{equation}\label{eq:slope-any}
    0<\sigma(\vb v_3)<\frac{1+2r}{\sqrt3}\quad\text{and}\quad\sigma(\vb v_3)\neq s(\bb).
\end{equation}
\end{theorem}

\begin{remark}[Comparison with Ref.~\cite{gelbwaser}]
Condition~\eqref{eq:slope-any} coincides with the slope condition, Eq.~(1), of Ref.~\cite{gelbwaser}, except for the single value $\sigma(\vb v_3)=s(\bb)$. For this value, $\beta_{\ast}=\bb$, so $b_2$ has its extremum, with value zero, at the bath temperature. Then $|b_2|$ increases on both sides of $\bb$, and no crossing occurs. Conditions~\eqref{eq:slope-dir} and \eqref{eq:slope-inv} additionally assign each admissible direction of the fast eigenvector to a definite side of the bath temperature.
\end{remark}

\begin{remark}[Singular point]
At a singular point, $\lambda_2=\lambda_3$~\cite{gelbwaser}, Eq.~\eqref{eq:delta} reduces to $\delta(t)=e^{2\lambda t}\delta(0)$, so the ordering of all initial thermal states is preserved for all times. The absence of the Mpemba effect at the singular point therefore follows directly, without reference to the fast eigenvector.
\end{remark}

%%%%%%%%%%%%%%
\section{Illustration}\label{sec:example}
We illustrate the above results using the three-state system of Refs.~\cite{luraz, mazo}. The energy levels are $\bm{E}=(0,\,0.1,\,0.7)^{\top}$, the barriers are $B_{12}=1.5$, $B_{13}=0.8$, and $B_{23}=1.2$, and the rates are given by Eq.~\eqref{eq:R_def} with $\Gamma=k_B=1$. The bath temperature is $T_b=0.1$, and the hot and warm temperatures are $T_h=1.3$ and $T_w=0.42$. For these parameters, $r=6$, and the non-zero eigenvalues are $\lambda_2\approx-2.357\times10^{-5}$ and $\lambda_3\approx-0.375$, which are distinct.

The zero of $b_2'$ is at $\beta_{\ast}\approx2.494$, i.e., $T_{\ast}\approx0.401>T_b$, so $0<\beta_{\ast}<\bb$ and by Theorem~\ref{thm:main} the system exhibits the direct Mpemba effect and, by Corollary~\ref{cor:coexist}, no inverse effect. The same conclusion follows from Theorem~\ref{thm:slope}: the slope of the fast eigenvector is $\sigma(\vb v_3)\approx1.797$, which lies in the direct window $s(\bb)\approx0.0196<\sigma(\vb v_3)<(1+2r)/\sqrt3\approx7.506$.

\begin{figure}
    \centering
    \includegraphics[width=\linewidth]{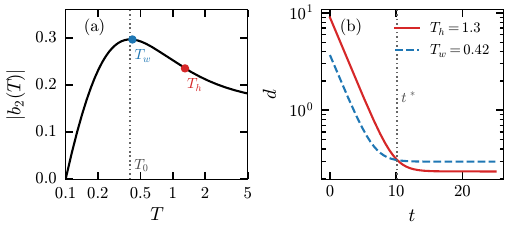}
    \caption{Three-state system with $\bm{E}=(0,0.1,0.7)^{\top}$, $B_{12}=1.5$, $B_{13}=0.8$, $B_{23}=1.2$, and $T_b=0.1$. (a)~Absolute overlap $|b_2(T)|$ of the initial thermal state with the slow eigenvector. Its unique extremum is at $T_{\ast}\approx0.401$; for $T>T_{\ast}$, $|b_2|$ decreases, so every pair $T_{\ast}\leq T_w<T_h$ exhibits the direct Mpemba effect. (b)~Distance from equilibrium, Eq.~\eqref{eq:metric}, for $T_h=1.3$ and $T_w=0.42$. The curves cross once, at $t^\ast\approx10.18$, as given by Eq.~\eqref{eq:tstar}.}
    \label{fig:threelevel}
\end{figure}

Both $T_w$ and $T_h$ lie above $T_{\ast}$, where $|b_2|$ is decreasing [Fig.~\ref{fig:threelevel}(a)], so $|b_2(T_h)|\approx0.235<|b_2(T_w)|\approx0.297$, and Eq.~\eqref{eq:crosscond} holds. With $b_3(T_h)\approx8.992$ and $b_3(T_w)\approx3.682$, Eq.~\eqref{eq:tstar} gives the crossover time $t^\ast\approx10.18$, in agreement with the numerical crossing of the distance curves in Fig.~\ref{fig:threelevel}(b). By Lemma~\ref{lem:crossing}, this is the only crossing.

%%%%%%%%%%%%%%
\section{Discussion}\label{sec:discussion}
The results of Sec.~\ref{sec:result} are obtained for the induced distance metric~\eqref{eq:metric}. For this metric, the crossing criterion of Lemma~\ref{lem:crossing} holds at all finite times, and the crossover time is given in closed form. 
For an $n$-state system with $n>3$, $b_2'$ is proportional to a sum of up to $n(n-1)/2$ exponentials, so Lemma~\ref{lem:crossing} and Lemma~\ref{lem:critical}  no longer hold, and $b_2$ may have several critical points. Both possibilities may help in proving the coexistence of the direct and inverse effects for \(n > 3\) level system.

%%%%%%%%%%%%%%
\section{Conclusion}\label{sec:conclusion}
In conclusion, we have derived the necessary and sufficient condition for the Markovian Mpemba effect in a three-state system with detailed balance by using a true distance metric, which arises naturally from the weighted Hilbert space in which the transition-rate matrix is Hermitian. Because the eigenvectors are orthogonal in this space, the squared distance from equilibrium is an exact sum of two exponentials. Using this structure, we have shown that two distance curves cross at most once, with a closed-form crossover time, and that the overlap with the slow eigenvector has a unique critical point, which is always a strict extremum. These two facts give the necessary and sufficient condition without the Lu-Raz criterion and without a separate saddle-point argument. The condition reproduces the known geometric criterion that the fast eigenvector be parallel to a tangent of the quasistatic locus, and decides whether the effect is direct or inverse, and shows that a three-state system can never exhibit both. 
%Extending this approach to $n$-state systems, where several crossings and several critical points are possible, remains an interesting direction for future work.
%%%%%%%%%%%%%%%%%%
%%%%%%%%%%%5
\begin{acknowledgments}
The author acknowledges IIT Mandi for fellowship, Dr Harsh Soni for discussion, and the use of Claude (Anthropic), an AI language model, as an assistant during the writing of this work.
\end{acknowledgments}
%%%%%%%%%%%
\appendix
\section{\label{appendix:R}Properties of the transition-rate matrix \texorpdfstring{$R$}{R}}

\emph{Format of the proofs.} In the appendices, for each result that we prove, we first write the statements $\sP$ and $\sQ$ and then the proof. For a result of the form ``if $\sP$, then $\sQ$'', we prove $\sP\Rightarrow\sQ$, i.e., we assume $\sP$ and derive $\sQ$. For a result of the form ``$\sP$ if and only if $\sQ$'', we prove the two implications separately: $\sP\Rightarrow\sQ$ ($\sQ$ is necessary for $\sP$) and $\sQ\Rightarrow\sP$ ($\sQ$ is sufficient for $\sP$).

\subsection{\texorpdfstring{$R$}{R} is self-adjoint in the weighted inner product space \texorpdfstring{$W$}{W}}
\pfhead{Statements.}
\begin{itemize}
    \item[$\sP$:] The rates satisfy the detailed balance condition~\eqref{eq:detailed_balance}, $R_{ij}\,\pi_j=R_{ji}\,\pi_i$ for all $i,j$.
    \item[$\sQ$:] $R$ is \emph{self-adjoint} in $W$, i.e., $\langle Ru, v \rangle = \langle u, Rv \rangle$ for all $u, v \in W$.
\end{itemize}
\pfhead{To prove:} $\sP\Rightarrow\sQ$.

\pfhead{Proof of $\sP\Rightarrow\sQ$.} We assume $\sP$.

\emph{Step 1: expanding both sides.} We expand both sides of the candidate identity $\langle Ru, v\rangle = \langle u, Rv\rangle$:
\begin{align}
    \langle Ru, v\rangle
        &= \sum_i \frac{(Ru)_i\,v_i}{\pi_i}
         = \sum_{i,j} \frac{R_{ij}\,u_j\,v_i}{\pi_i}, \\[4pt]
    \langle u, Rv\rangle
        &= \sum_i \frac{u_i\,(Rv)_i}{\pi_i}
         = \sum_{i,j} \frac{R_{ij}\,v_j\,u_i}{\pi_i}.
\end{align}
\emph{Step 2: relabelling the dummy indices.} Swapping the dummy indices $i \leftrightarrow j$ in the second sum gives
\begin{equation}
    \langle u, Rv\rangle
        \;=\; \sum_{i,j} \frac{R_{ji}\,v_i\,u_j}{\pi_j}.
\end{equation}
Hence
\begin{equation}
    \langle Ru, v\rangle - \langle u, Rv\rangle
        \;=\; \sum_{i,j} u_j\,v_i
              \left(\frac{R_{ij}}{\pi_i} - \frac{R_{ji}}{\pi_j}\right).
\end{equation}
\emph{Step 3: using detailed balance.} Dividing the detailed balance condition~\eqref{eq:detailed_balance} by $\pi_i\pi_j$, we get
$R_{ij}/\pi_i = R_{ji}/\pi_j$ for all $i,j$, so every term in the sum vanishes
identically, giving
\begin{equation}
    \langle Ru, v\rangle \;=\; \langle u, Rv\rangle
    \qquad \forall\; u, v \in W.
\end{equation}
\emph{Step 4: conclusion.} This is $\sQ$: the rate matrix $R$ is \textbf{self-adjoint} with respect to the $\boldsymbol{\pi}$-weighted inner product on $W$. Hence $\sP\Rightarrow\sQ$ is proved.
Self-adjointness guarantees that $R$ has \emph{real eigenvalues} and that its eigenvectors can be chosen to form an orthonormal basis of the weighted inner product space \(W\).
%%%%%%%%%%%%%%%%%%%%%%%%%%%%%%%%%%%%%%%%%%%%%%%%%%%%%%%%%%%%%%%%%%%%%%%%
\subsection{\texorpdfstring{$R$}{R} is negative semi-definite in \texorpdfstring{$W$}{W}}
\pfhead{Statements.}
\begin{itemize}
    \item[$\sP$:] $R$ is a transition-rate matrix, i.e., $R_{ij}\geq0$ for $i\neq j$ and $R_{ii}=-\sum_{k\neq i}R_{ki}$, and its rates satisfy the detailed balance condition~\eqref{eq:detailed_balance}.
    \item[$\sQ$:] $R$ is negative semi-definite in $W$, i.e.,
    \begin{equation}
        \langle Ru, u \rangle \;\leq\; 0 \qquad \forall\; u \in W.
    \end{equation}
\end{itemize}
\pfhead{To prove:} $\sP\Rightarrow\sQ$.

\pfhead{Proof of $\sP\Rightarrow\sQ$.} We assume $\sP$.

\emph{Step 1: expanding the inner product.} Expanding the inner product,
\begin{align}
    \langle Ru, u \rangle
    \;&=\; \sum_i \frac{(Ru)_i\, u_i}{\pi_i}  \notag\\
    \;&=\; \sum_{i,j} \frac{R_{ij}\, u_j\, u_i}{\pi_i}.
\end{align}
\emph{Step 2: separating diagonal and off-diagonal terms.} We split the diagonal and off-diagonal parts using $R_{ii} = -\sum_{j \neq i} R_{ji}$:
\begin{align}\label{eq:split}
    \langle Ru, u \rangle
    \;&=\; \sum_i \frac{R_{ii}\,u_i^2}{\pi_i}
         + \sum_{i \neq j} \frac{R_{ij}\,u_j\,u_i}{\pi_i} \notag\\
    \;&=\; -\sum_{i\neq j} \frac{R_{ji}\,u_i^2}{\pi_i}
         + \sum_{i \neq j} \frac{R_{ij}\,u_i\,u_j}{\pi_i}.
\end{align}
\emph{Step 3: using detailed balance.} For $i\neq j$, we define
\begin{equation}\label{eq:Lambda}
    \Lambda_{ij} \;:=\; R_{ij}\,\pi_j \;=\; R_{ji}\,\pi_i \;\geq\; 0 ,
\end{equation}
where the second equality is the detailed balance condition~\eqref{eq:detailed_balance}. It is symmetric, $\Lambda_{ij}=\Lambda_{ji}$. From Eq.~\eqref{eq:Lambda},
\begin{equation*}
    R_{ij}=\frac{\Lambda_{ij}}{\pi_j}, \qquad R_{ji}=\frac{\Lambda_{ij}}{\pi_i}.
\end{equation*}
Substituting these into Eq.~\eqref{eq:split}, we get
\begin{align*}
    \langle Ru, u \rangle
    \;&=\; -\sum_{i\neq j}\Lambda_{ij}\,\frac{u_i^2}{\pi_i^2}
          +\sum_{i\neq j}\Lambda_{ij}\,\frac{u_i\,u_j}{\pi_i\,\pi_j} \\
    \;&=\; \sum_{i\neq j}\Lambda_{ij}\left(x_i x_j-x_i^2\right),
    \qquad x_i=\frac{u_i}{\pi_i}.
\end{align*}
\emph{Step 4: symmetrising the sum.} Swapping the dummy indices $i \leftrightarrow j$ and using $\Lambda_{ij}=\Lambda_{ji}$, the same quantity can also be written as
\begin{equation*}
    \langle Ru, u \rangle \;=\; \sum_{i\neq j}\Lambda_{ij}\left(x_i x_j-x_j^2\right).
\end{equation*}
Taking half of the sum of the two expressions,
\begin{align*}
    \langle Ru, u \rangle
    \;&=\; \frac{1}{2}\sum_{i \neq j} \Lambda_{ij}
          \bigl(2x_i x_j - x_i^2 - x_j^2\bigr) \\
    \;&=\; -\frac{1}{2}\sum_{i \neq j} \Lambda_{ij}
          \left(x_i - x_j\right)^2.
\end{align*}
\emph{Step 5: conclusion.} Since $\Lambda_{ij}\geq0$ and $(x_i-x_j)^2\geq0$, every term in the above sum is non-negative. Writing $x_i=u_i/\pi_i$ again, we have
\begin{equation}\label{eq:neg_semidef}
    \boxed{\langle Ru, u \rangle
    \;=\; -\frac{1}{2}\sum_{i \neq j} \Lambda_{ij}\left(\frac{u_i}{\pi_i} - \frac{u_j}{\pi_j}\right)^{\!2}
    \;\leq\; 0.}
\end{equation}
This is $\sQ$: $R$ is \textbf{negative semi-definite} in the weighted inner product space \(W\). Hence $\sP\Rightarrow\sQ$ is proved.

It follows that \(R\) has non-positive eigenvalues: if $R\vb v=\lambda\vb v$ with $\vb v\neq\vb 0$, then $\lambda\,\nrm{\vb v}^2=\ip{R\vb v}{\vb v}\leq0$, so $\lambda\leq0$.

%%%%%%%%%%%%%%%
\subsection{\texorpdfstring{$\boldsymbol{\pi}$}{pi} is the eigenvector of \texorpdfstring{$R$}{R} with eigenvalue zero}
\pfhead{Statements.}
\begin{itemize}
    \item[$\sP$:] $R$ is a transition-rate matrix, $R_{ii}=-\sum_{k\neq i}R_{ki}$, whose rates satisfy the detailed balance condition~\eqref{eq:detailed_balance}.
    \item[$\sQ$:] $\boldsymbol{\pi} = (\pi_1, \ldots, \pi_n)^\top$ is an eigenvector of $R$ with eigenvalue zero, i.e., $R\boldsymbol{\pi}=\mathbf 0$.
\end{itemize}
\pfhead{To prove:} $\sP\Rightarrow\sQ$.

\pfhead{Proof of $\sP\Rightarrow\sQ$.} We assume $\sP$.

\emph{Step 1: components of $R\boldsymbol{\pi}$.} The $i$-th component of $R\boldsymbol{\pi}$ reads
\begin{align*}
    (R\boldsymbol{\pi})_i
    \;&=\; \sum_j R_{ij}\,\pi_j \\
    \;&=\; R_{ii}\,\pi_i + \sum_{j \neq i} R_{ij}\,\pi_j.
\end{align*}
\emph{Step 2: substituting the diagonal elements.} Substituting $R_{ii} = -\sum_{j \neq i} R_{ji}$,
\begin{equation*}
    (R\boldsymbol{\pi})_i
    \;=\; -\pi_i \sum_{j \neq i} R_{ji}
         + \sum_{j \neq i} R_{ij}\,\pi_j.
\end{equation*}
\emph{Step 3: using detailed balance.} Applying detailed balance $R_{ij}\,\pi_j = R_{ji}\,\pi_i$ term by term,
\begin{equation*}
    (R\boldsymbol{\pi})_i
    \;=\; -\pi_i \sum_{j \neq i} R_{ji}
         + \sum_{j \neq i} R_{ji}\,\pi_i
    \;=\; 0.
\end{equation*}
\emph{Step 4: conclusion.} Hence
\begin{equation}\label{eq:zero_eigenvalue}
    \boxed{R\,\boldsymbol{\pi} \;=\; \mathbf{0},}
\end{equation}
which is $\sQ$: $\boldsymbol{\pi}$ is an eigenvector of $R$ corresponding to the eigenvalue $\lambda = 0$. Hence $\sP\Rightarrow\sQ$ is proved. For an ergodic chain, this eigenvalue is simple, so $\lambda_2<0$.
%%%%%%%%%%%%%%%
\section{\label{app:Ndist}Properties of the distance metric for an \texorpdfstring{$n$}{n}-state system}
\subsection{\label{app:time}Monotonic relaxation to equilibrium}
\pfhead{Statements.}
\begin{itemize}
    \item[$\sP$:] $p(t)$ is a solution of the master equation~\eqref{eq:master}, whose rates satisfy the detailed balance condition~\eqref{eq:detailed_balance}.
    \item[$\sQ$:] $d(p(t), \boldsymbol{\pi})$ is non-increasing in time, i.e., $d(p(t_2),\boldsymbol{\pi})\leq d(p(t_1),\boldsymbol{\pi})$ for all $t_2\geq t_1\geq0$.
\end{itemize}
\pfhead{To prove:} $\sP\Rightarrow\sQ$.

\pfhead{Proof of $\sP\Rightarrow\sQ$.} We assume $\sP$.

\emph{Step 1: equation for the deviation.} We define the deviation from equilibrium
\begin{equation*}
    \boldsymbol{\delta}(t) \;=\; p(t) - \boldsymbol{\pi},
\end{equation*}
so that $d(p(t),\boldsymbol{\pi}) = \|\boldsymbol{\delta}(t)\|$.  Since $\boldsymbol{\pi}$
is a fixed point of the dynamics ($R\boldsymbol{\pi} = \mathbf{0}$), the
deviation satisfies the same linear equation:
\begin{align}\label{eq:delta_ode}
    \dot{\boldsymbol{\delta}}(t)
    \;&=\; \dot{p}(t) \nonumber \\
    \;&=\; R\,p(t) \nonumber \\
    \;&=\; R\bigl(\boldsymbol{\delta}(t) + \boldsymbol{\pi}\bigr) \nonumber \\
    \;&=\; R\,\boldsymbol{\delta}(t) + R\,\boldsymbol{\pi} \nonumber \\
    \;&=\; R\,\boldsymbol{\delta}(t).
\end{align}
It therefore suffices to show that $\|\boldsymbol{\delta}(t)\|$ is non-increasing.

\emph{Step 2: working with the squared distance.} Since $\|\boldsymbol{\delta}(t)\|^2 = \langle \boldsymbol{\delta}(t), \boldsymbol{\delta}(t)\rangle \geq 0$, it is
more convenient to work with the squared distance $D(t) = \|\boldsymbol{\delta}(t)\|^2$.
Clearly, $\|\boldsymbol{\delta}(t)\|$ is non-increasing if and only if $D(t)$ is
non-increasing, i.e.\ $\dot D(t) \leq 0$.

\emph{Step 3: time derivative of the squared distance.} Differentiating with respect to time and using
Eq.~\eqref{eq:delta_ode},
\begin{align}
    \dot{D}(t)
    &\;=\; \frac{d}{dt}\langle \boldsymbol{\delta}(t), \boldsymbol{\delta}(t)\rangle \notag\\
    &\;=\; \langle \dot{\boldsymbol{\delta}}(t), \boldsymbol{\delta}(t)\rangle
          + \langle \boldsymbol{\delta}(t), \dot{\boldsymbol{\delta}}(t)\rangle \notag\\
    &\;=\; \langle R\,\boldsymbol{\delta}(t), \boldsymbol{\delta}(t)\rangle
          + \langle \boldsymbol{\delta}(t), R\,\boldsymbol{\delta}(t)\rangle \notag\\
    &\;=\; 2\,\langle R\,\boldsymbol{\delta}(t), \boldsymbol{\delta}(t)\rangle,
\end{align}
where the last step uses the self-adjointness of $R$.

\emph{Step 4: using negative semi-definiteness.} From the negative semi-definiteness of $R$ established in
equation~\eqref{eq:neg_semidef}, we have for any vector $v \in W$:
\begin{equation}
    \langle Rv, v\rangle
    \;=\; -\frac{1}{2}\sum_{i\neq j}\Lambda_{ij}\left(\frac{v_i}{\pi_i} - \frac{v_j}{\pi_j}\right)^{\!2}
    \;\leq\; 0.
\end{equation}
Setting $v = \boldsymbol{\delta}(t)$,
\begin{align*}
    \langle R\,\boldsymbol{\delta}(t),\, \boldsymbol{\delta}(t)\rangle
    \;&=\; -\frac{1}{2}\sum_{i\neq j}\Lambda_{ij}
          \left(\frac{\delta_i(t)}{\pi_i} - \frac{\delta_j(t)}{\pi_j}\right)^{\!2} \\
    \;&\leq\; 0.
\end{align*}
\emph{Step 5: conclusion.} Therefore,
\begin{align}\label{eq:Ddot}
    \dot{D}(t)
    \;&=\; 2\langle R\,\boldsymbol{\delta}(t), \boldsymbol{\delta}(t)\rangle \nonumber \\
    \;&=\; -\sum_{i\neq j}\Lambda_{ij}
          \left(\frac{\delta_i(t)}{\pi_i}-\frac{\delta_j(t)}{\pi_j}\right)^{\!2}
    \;\leq\; 0,
\end{align}
which proves that $D(t) = \|\boldsymbol{\delta}(t)\|^2$ is non-increasing and hence
$d(p(t), \boldsymbol{\pi}) = \|\boldsymbol{\delta}(t)\|$ is non-increasing in time. This is $\sQ$, so $\sP\Rightarrow\sQ$ is proved.

\subsection{\label{app:temp}Monotonicity of the distance with temperature}

The proof in this section holds for any non-degenerate $n$-state system.

\pfhead{Statements.}
\begin{itemize}
    \item[$\sP$:] $T_n$ and $T_f$ are two initial temperatures on the same side of $T_b$, and $T_f$ is farther from $T_b$, i.e., $T_f>T_n>T_b$ or $T_f<T_n<T_b$.
    \item[$\sQ$:] The state at $T_f$ is farther from equilibrium, i.e., $d\bigl(p(T_f),\boldsymbol{\pi}\bigr)>d\bigl(p(T_n),\boldsymbol{\pi}\bigr)$.
\end{itemize}
\pfhead{To prove:} $\sP\Rightarrow\sQ$. For this, we show that $d(p(T), \boldsymbol{\pi})$ is strictly increasing in $T$ for $T > T_b$ and strictly decreasing in $T$ for $T<T_b$.

\pfhead{Proof of $\sP\Rightarrow\sQ$.}

\emph{Step 1: setting up.} Both $p(T)$ and $\boldsymbol{\pi}$ are Boltzmann distributions,
at temperatures $T$ and $T_b$ respectively:
\begin{align*}
    p_i(T) \;&=\; \frac{e^{-E_i/k_BT}}{Z(T)}, \\
    \pi_i  \;&=\; \frac{e^{-E_i/k_BT_b}}{Z(T_b)}
\end{align*}
with $Z(T) = \sum_j e^{-E_j/k_BT}$.  We wish to show that
\begin{align*}
    \frac{d}{dT}\,d(T) \;&>\; 0 \qquad \text{for } T > T_b,\\
    \frac{d}{dT}\,d(T) \;&<\; 0 \qquad \text{for } T < T_b,
\end{align*}
where $d(T)\equiv d\bigl(p(T),\boldsymbol{\pi}\bigr)$, i.e., $d^2(T) = \|p(T) - \boldsymbol{\pi}\|^2 = \sum_i (p_i(T) -
\pi_i)^2/\pi_i$.

\emph{Step 2: derivative of the squared distance.} Differentiating the squared distance with respect to $T$,
\begin{align}\label{eq:dDdT}
   2\, d(T) \, \frac{d}{dT}\,d(T)
    \;&=\; \frac{d}{dT}\,\langle p(T) - \boldsymbol{\pi},\, p(T) - \boldsymbol{\pi}\rangle \nonumber \\
    \;&=\; 2\left\langle \frac{dp(T)}{dT},\, p(T) - \boldsymbol{\pi}\right\rangle \nonumber \\
    \;&=\; 2\left\langle \dot{p},\, p - \boldsymbol{\pi}\right\rangle,
\end{align}
where the dot denotes differentiation with respect to $T$, and we drop the
argument $T$ for brevity.  Since $d(T)>0$ for $T\neq T_b$, the sign of $d'(T)$ is therefore determined by the
inner product $\langle \dot{p},\, p - \boldsymbol{\pi}\rangle$.

\emph{Step 3: derivative of the Boltzmann distribution.} Differentiating $p_i(T) = e^{-E_i/k_BT}/Z(T)$ with respect to $T$,
\begin{align*}
    \dot{p}_i
    \;&=\; \frac{E_i}{k_BT^2}\,p_i
         - p_i\,\frac{\dot{Z}}{Z} \\
    \;&=\; p_i\left(\frac{E_i}{k_BT^2} - \frac{\dot{Z}}{Z}\right).
\end{align*}
Now $\dot{Z}/Z = \sum_j p_j\, E_j / k_BT^2 = \langle E\rangle_T / k_BT^2$,
where $\langle E\rangle_T = \sum_j p_j(T)\,E_j$.   Therefore
\begin{equation}\label{eq:pdot}
    \dot{p}_i
    \;=\; \frac{p_i}{k_BT^2}\left(E_i - \langle E\rangle_T\right).
\end{equation}
\emph{Step 4: the inner product as a covariance.} Substituting Eq.~\eqref{eq:pdot} into Eq.~\eqref{eq:dDdT},
\begin{align}
    \left\langle \dot{p},\, p - \boldsymbol{\pi}\right\rangle
    &\;=\; \sum_i \frac{\dot{p}_i\,(p_i - \pi_i)}{\pi_i} \notag\\[4pt]
    &\;=\; \frac{1}{k_BT^2}\sum_i (E_i - \langle E\rangle_T)
           \,\frac{p_i\,(p_i - \pi_i)}{\pi_i}.
\end{align}

We define $f_i = p_i/\pi_i$ and consider
\begin{align}\label{eq:innerpdotminuspi}
    \left\langle \dot{p},\, p - \boldsymbol{\pi}\right\rangle
    &\;=\; \frac{1}{k_BT^2}\sum_i (E_i - \langle E\rangle_T)
           \,f_i\,(p_i-\pi_i) \nonumber \\
    &\;=\;\frac{1}{k_BT^2}\sum_i (E_i - \langle E\rangle_T)
           \,f_i\,p_i \nonumber \\
           & \; \quad - \frac{1}{k_BT^2}\sum_i (E_i - \langle E\rangle_T)
           \,f_i\,\pi_i \nonumber \\
           &\;=\;\frac{1}{k_BT^2}\bigl( \langle Ef\rangle_T -\langle E\rangle_T \langle f\rangle_T\bigr) \nonumber \\
           & \; \quad  - \frac{1}{k_BT^2}\bigl(\langle E\rangle_T - \langle E\rangle_T \bigr) \nonumber \\
           & \; = \; \frac{1}{k_BT^2} \mathrm{Cov}_T(E,\,f). 
\end{align}

\emph{Step 5: dependence of $f_i$ on $E_i$.} Since
\begin{equation}
    f_i \;=\; \frac{p_i(T)}{\pi_i}
    \;=\; \frac{Z(T_b)}{Z(T)}\,e^{-E_i\left(\frac{1}{k_BT} - \frac{1}{k_BT_b}\right)}.
\end{equation}
For $T > T_b$, the coefficient $1/k_BT - 1/k_BT_b < 0$, so $f_i$ is
a strictly increasing function of $E_i$; for $T<T_b$, the coefficient $1/k_BT - 1/k_BT_b > 0$, so $f_i$ is a strictly decreasing function of $E_i$.

\emph{Step 6: a covariance identity.} For any two functions $\phi, \psi$
and any probability distribution $p$,
\begin{equation}\label{eq:cov_identity}
    \mathrm{Cov}(\phi,\,\psi)
    \;=\; \frac{1}{2}\sum_{i,j}(\phi_i - \phi_j)(\psi_i - \psi_j)\,p_i\,p_j.
\end{equation}
To verify it, we expand the right-hand side:

\begin{align*}
    \frac{1}{2}\sum_{i,j} &\,(\phi_i - \phi_j)  (\psi_i - \psi_j)\,p_i\,p_j \\
     &=\; \frac{1}{2}\sum_{i,j} \bigl(\phi_i\psi_i - \phi_i\psi_j - \phi_j\psi_i + \phi_j\psi_j\bigr)\,p_i\,p_j \\
    &=\; \sum_{i,j}\phi_i\psi_i\,p_i\,p_j - \sum_{i,j}\phi_i\psi_j\,p_i\,p_j \\
    &=\; \langle\phi\psi\rangle_T - \langle\phi\rangle_T\langle\psi\rangle_T \\
    &=\; \mathrm{Cov}_T(\phi,\psi). 
\end{align*}
\emph{Step 7: sign of the covariance.} Applying identity~\eqref{eq:cov_identity} with $\phi_i = E_i$ and
$\psi_i = f_i$,
\begin{equation}\label{eq:cov_sum}
    \mathrm{Cov}_T(E,\,f)
    \;=\; \frac{1}{2}\sum_{i,j}(E_i - E_j)(f_i - f_j)\,p_i\,p_j.
\end{equation}
Now observe that for $T > T_b$, since $f_i$ is strictly increasing in $E_i$,
\begin{equation*}
    (E_i - E_j)(f_i - f_j) \;\geq\; 0 \qquad \forall\; i,j,
\end{equation*}
with equality only when $E_i = E_j$.  Since $p_i > 0$ for all $i$, every
term in the sum~\eqref{eq:cov_sum} is non-negative, and the terms with $E_i\neq E_j$ are strictly positive. For a non-degenerate spectrum, therefore,
\begin{align}\label{eq:covpositive}
    \mathrm{Cov}_T(E,\,f)
    \;&=\; \frac{1}{2}\sum_{i,j}(E_i-E_j)(f_i-f_j)\,p_i\,p_j \nonumber \\
    \;&>\; 0 \qquad (T>T_b).
\end{align}
For $T<T_b$, $f_i$ is strictly decreasing in $E_i$, so $(E_i-E_j)(f_i-f_j)\leq0$ for all $i,j$, with equality only when $E_i=E_j$. The same argument then gives
\begin{equation}\label{eq:covnegative}
    \mathrm{Cov}_T(E,\,f) \;<\; 0 \qquad (T<T_b).
\end{equation}

\emph{Step 8: conclusion.} Considering Eqs.~\eqref{eq:dDdT} and \eqref{eq:innerpdotminuspi},
\begin{equation}\label{eq:ddT}
    \frac{d}{dT}\,d(T) \; = \; \frac{1}{d(T)}\left\langle \dot{p},\, p -\boldsymbol{\pi}\right\rangle
    \; =\; \frac{\mathrm{Cov}_T(E,\,f)}{k_BT^2\,d(T)} ,
\end{equation}
which, by Eqs.~\eqref{eq:covpositive} and \eqref{eq:covnegative}, is positive for $T>T_b$ and negative for $T<T_b$.
Thus \(d(T)\) is strictly increasing in \(T\) for \(T>T_b\) and strictly decreasing in \(T\) for \(T<T_b\). Now we assume $\sP$. If $T_f>T_n>T_b$, then $d(T_f)>d(T_n)$, because $d$ is strictly increasing there. If $T_f<T_n<T_b$, then again $d(T_f)>d(T_n)$, because $d$ is strictly decreasing there. This is $\sQ$, so $\sP\Rightarrow\sQ$ is proved.

\emph{Step 9: the same result in terms of $\beta$.} Since $\beta=1/k_BT$ is strictly decreasing in $T$, $T_f>T_n>T_b$ is the same as $\beta_f<\beta_n<\bb$, and $T_f<T_n<T_b$ is the same as $\beta_f>\beta_n>\bb$. Hence, for $\beta_n,\beta_f$ on the same side of $\bb$,
\begin{equation}\label{eq:initial}
\begin{split}
    &|\beta_f-\bb|>|\beta_n-\bb| \\
    &\quad\Longrightarrow\quad d\bigl(\vb p(\beta_f),\bpi\bigr)>d\bigl(\vb p(\beta_n),\bpi\bigr).
\end{split}
\end{equation}
%%%%%%%%%%%%%%%
%%%%%%%%%%%%%%
%%%%%%%%%
%%%%%%%%%%%%%%%%%%%%%%%%%%%%%%%%%%%%%%%%%%%%%%%%%%%%%%%%%%%%%%%%%%%%%%%%
\section{\label{app:spectral}Expansion in the eigenvectors of \texorpdfstring{$R$}{R} and spectral form of the distance}
In this appendix, we give the detailed calculation behind Eqs.~\eqref{eq:expansion}--\eqref{eq:Dt}. We use the results of Appendix~\ref{appendix:R}: $R$ is self-adjoint in $W$, its eigenvalues are real, ordered as $0=\lambda_1>\lambda_2\geq\cdots\geq\lambda_n$, and its eigenvectors $\vb v_1,\ldots,\vb v_n$ form an orthonormal basis of $W$,
\begin{equation}\label{eq:orthonormal}
    \ip{\vb v_k}{\vb v_m} \;=\; \delta_{km},
\end{equation}
where $\delta_{km}$ is the Kronecker delta.

%%%%%%%%%%%%%%%%%%%%%%%%%%%%%%%%%%%%%%%%%%%%%%%%%%%%%%%%%%%%%%%%%%%%%%%%
\subsection{\label{app:spec-v1}The eigenvector with eigenvalue zero}
\emph{Step 1: normalisation of $\bpi$.} By Appendix~\ref{appendix:R}, $R\bpi=\vb 0$, so $\bpi$ is an eigenvector with eigenvalue $\lambda_1=0$. Its norm in $W$ is
\begin{equation*}
    \ip{\bpi}{\bpi} \;=\; \sum_i\frac{\pi_i\,\pi_i}{\pi_i} \;=\; \sum_i\pi_i \;=\; 1 .
\end{equation*}
Hence $\bpi$ is already normalised, and we can take $\vb v_1=\bpi$.

\emph{Step 2: orthogonality to $\bpi$.} For $k\geq2$, orthogonality to $\vb v_1$ gives
\begin{equation}\label{eq:sumvk_app}
    0 \;=\; \ip{\vb v_k}{\bpi} \;=\; \sum_i\frac{(v_k)_i\,\pi_i}{\pi_i} \;=\; \sum_i (v_k)_i ,
    \qquad k\geq2 .
\end{equation}
In other words, every eigenvector other than $\bpi$ lies in the hyperplane $\mathcal T$ of Eq.~\eqref{eq:hyperplane}.

%%%%%%%%%%%%%%%%%%%%%%%%%%%%%%%%%%%%%%%%%%%%%%%%%%%%%%%%%%%%%%%%%%%%%%%%
\subsection{\label{app:spec-expansion}Expansion of a vector in an orthonormal basis}
\emph{Step 1: writing a vector in the basis.} Since $\{\vb v_k\}_{k=1}^{n}$ is a basis of $W$, any vector $\vb x\in W$ can be written as
\begin{equation*}
    \vb x \;=\; \sum_{k=1}^{n} a_k\,\vb v_k
\end{equation*}
for some numbers $a_k$.

\emph{Step 2: finding the coefficients.} Taking the inner product of both sides with $\vb v_m$ and using Eq.~\eqref{eq:orthonormal},
\begin{equation*}
    \ip{\vb v_m}{\vb x} \;=\; \sum_{k=1}^{n} a_k\,\ip{\vb v_m}{\vb v_k}
    \;=\; \sum_{k=1}^{n} a_k\,\delta_{mk} \;=\; a_m .
\end{equation*}
Hence the coefficients are the projections of $\vb x$ on the eigenvectors, and
\begin{equation}\label{eq:onbexpansion}
    \vb x \;=\; \sum_{k=1}^{n} \ip{\vb v_k}{\vb x}\,\vb v_k .
\end{equation}

%%%%%%%%%%%%%%%%%%%%%%%%%%%%%%%%%%%%%%%%%%%%%%%%%%%%%%%%%%%%%%%%%%%%%%%%
\subsection{\label{app:spec-deviation}Expansion of the initial deviation}
\emph{Step 1: definition of the overlaps.} We now take $\vb x=\vb p(\beta)-\bpi$ in Eq.~\eqref{eq:onbexpansion} and define the overlaps
\begin{equation*}
    b_k(\beta) \;\equiv\; \ip{\vb v_k}{\vb p(\beta)-\bpi}, \qquad k=1,\ldots,n,
\end{equation*}
so that
\begin{equation*}
    \vb p(\beta)-\bpi \;=\; \sum_{k=1}^{n} b_k(\beta)\,\vb v_k .
\end{equation*}

\emph{Step 2: the term $k=1$ vanishes.} With $\vb v_1=\bpi$,
\begin{align*}
    b_1(\beta) \;&=\; \ip{\bpi}{\vb p(\beta)-\bpi}
    \;=\; \sum_i\frac{\pi_i\,\bigl(p_i(\beta)-\pi_i\bigr)}{\pi_i} \\
    \;&=\; \sum_i p_i(\beta)-\sum_i\pi_i \;=\; 1-1 \;=\; 0,
\end{align*}
because both $\vb p(\beta)$ and $\bpi$ are normalised probability vectors. Hence the sum starts at $k=2$:
\begin{equation*}
    \boxed{\vb p(\beta)-\bpi \;=\; \sum_{k=2}^{n} b_k(\beta)\,\vb v_k ,}
\end{equation*}
which is Eq.~\eqref{eq:expansion}. Physically, the equilibrium component of every normalised initial state is exactly $\bpi$, so the deviation contains only the relaxing modes $k\geq2$.

\emph{Step 3: the overlaps as averages.} For $k\geq2$, we write the inner product explicitly:
\begin{align*}
    b_k(\beta) \;&=\; \sum_i\frac{(v_k)_i\,\bigl(p_i(\beta)-\pi_i\bigr)}{\pi_i} \\
    \;&=\; \sum_i\frac{(v_k)_i}{\pi_i}\,p_i(\beta)-\sum_i\frac{(v_k)_i}{\pi_i}\,\pi_i \\
    \;&=\; \sum_i\frac{(v_k)_i}{\pi_i}\,p_i(\beta)-\sum_i (v_k)_i .
\end{align*}
By Eq.~\eqref{eq:sumvk_app}, the last sum is zero. Defining
\begin{equation*}
    c^{(k)}_i \;=\; \frac{(v_k)_i}{\pi_i},
\end{equation*}
we obtain
\begin{equation*}
    \boxed{b_k(\beta) \;=\; \sum_i c^{(k)}_i\,p_i(\beta),}
\end{equation*}
which is Eq.~\eqref{eq:overlaps}. Thus $b_k(\beta)$ is the average of the vector $\vb c^{(k)}$ in the thermal state $\vb p(\beta)$.

%%%%%%%%%%%%%%%%%%%%%%%%%%%%%%%%%%%%%%%%%%%%%%%%%%%%%%%%%%%%%%%%%%%%%%%%
\subsection{\label{app:spec-left}\texorpdfstring{$\vb c^{(k)}$}{c(k)} is a left eigenvector of \texorpdfstring{$R$}{R}}
\pfhead{Statements.}
\begin{itemize}
    \item[$\sP$:] $R\vb v_k=\lambda_k\vb v_k$, the rates satisfy the detailed balance condition~\eqref{eq:detailed_balance}, and $c^{(k)}_i=(v_k)_i/\pi_i$.
    \item[$\sQ$:] $\vb c^{(k)}$ is a left eigenvector of $R$ with eigenvalue $\lambda_k$, i.e., $\bigl(\vb c^{(k)}\bigr)^{\top}R=\lambda_k\bigl(\vb c^{(k)}\bigr)^{\top}$. In components, $\sum_i c^{(k)}_i R_{ij}=\lambda_k\,c^{(k)}_j$ for every $j$.
\end{itemize}
\pfhead{To prove:} $\sP\Rightarrow\sQ$.

\pfhead{Proof of $\sP\Rightarrow\sQ$.} We assume $\sP$.

\emph{Step 1: the components of $\bigl(\vb c^{(k)}\bigr)^{\top}R$.} The $j$-th component of the left-hand side is
\begin{equation*}
    \sum_i c^{(k)}_i R_{ij} \;=\; \sum_i (v_k)_i\,\frac{R_{ij}}{\pi_i}.
\end{equation*}
\emph{Step 2: using detailed balance.} The detailed balance condition~\eqref{eq:detailed_balance} can be written as $R_{ij}/\pi_i=R_{ji}/\pi_j$. Substituting it,
\begin{align*}
    \sum_i c^{(k)}_i R_{ij} \;&=\; \sum_i (v_k)_i\,\frac{R_{ji}}{\pi_j}
    \;=\; \frac{1}{\pi_j}\sum_i R_{ji}\,(v_k)_i \\
    \;&=\; \frac{(R\vb v_k)_j}{\pi_j}
    \;=\; \frac{\lambda_k\,(v_k)_j}{\pi_j}
    \;=\; \lambda_k\,c^{(k)}_j ,
\end{align*}
where we have used $R\vb v_k=\lambda_k\vb v_k$. This is $\sQ$: $\vb c^{(k)}$ is a left eigenvector of $R$ with eigenvalue $\lambda_k$. Hence $\sP\Rightarrow\sQ$ is proved.

%%%%%%%%%%%%%%%%%%%%%%%%%%%%%%%%%%%%%%%%%%%%%%%%%%%%%%%%%%%%%%%%%%%%%%%%
\subsection{\label{app:spec-notequal}The components of \texorpdfstring{$\vb c^{(k)}$}{c(k)} are not all equal}
\pfhead{Statements.}
\begin{itemize}
    \item[$\sP$:] $k\geq2$, and $\vb v_k$ is a normalised eigenvector of $R$ orthogonal to $\vb v_1=\bpi$.
    \item[$\sQ$:] The components of $\vb c^{(k)}$ are not all equal.
\end{itemize}
\pfhead{To prove:} $\sP\Rightarrow\sQ$.

\pfhead{Proof of $\sP\Rightarrow\sQ$ (by contradiction).} We assume $\sP$ and suppose that $\sQ$ is false.

\emph{Step 1: assuming equal components.} Suppose that $c^{(k)}_i=c$ for all $i$. Then $(v_k)_i=c\,\pi_i$, and, by Eq.~\eqref{eq:sumvk_app},
\begin{equation*}
    0 \;=\; \sum_i (v_k)_i \;=\; c\sum_i\pi_i \;=\; c .
\end{equation*}
\emph{Step 2: contradiction.} Hence $c=0$ and $\vb v_k=\vb 0$, which contradicts $\nrm{\vb v_k}=1$. Therefore the components of $\vb c^{(k)}$ are not all equal, which is $\sQ$. Hence $\sP\Rightarrow\sQ$ is proved. Equivalently, $\vb v_k$ cannot be proportional to $\bpi$, because $\bpi\notin\mathcal T$ while $\vb v_k\in\mathcal T$.

%%%%%%%%%%%%%%%%%%%%%%%%%%%%%%%%%%%%%%%%%%%%%%%%%%%%%%%%%%%%%%%%%%%%%%%%
\subsection{\label{app:spec-bath}Overlaps vanish at the bath temperature}
\pfhead{Statements.}
\begin{itemize}
    \item[$\sP$:] The initial inverse temperature is the bath value, $\beta=\bb$.
    \item[$\sQ$:] All overlaps vanish, $b_k(\bb)=0$ for every $k$.
\end{itemize}
\pfhead{To prove:} $\sP\Rightarrow\sQ$.

\pfhead{Proof of $\sP\Rightarrow\sQ$.} We assume $\sP$. Then the initial state is the equilibrium state, $\vb p(\bb)=\bpi$. Hence
\begin{equation*}
    b_k(\bb) \;=\; \ip{\vb v_k}{\bpi-\bpi} \;=\; \ip{\vb v_k}{\vb 0} \;=\; 0
\end{equation*}
for every $k$, which is $\sQ$. Hence $\sP\Rightarrow\sQ$ is proved.

%%%%%%%%%%%%%%%%%%%%%%%%%%%%%%%%%%%%%%%%%%%%%%%%%%%%%%%%%%%%%%%%%%%%%%%%
\subsection{\label{app:spec-time}Time evolution and the squared distance}
\emph{Step 1: expansion with time-dependent coefficients.} Let $\boldsymbol{\delta}(t)=\vb p(t)-\bpi$, with $\vb p(0)=\vb p(\beta)$. As shown in Appendix~\ref{app:time}, $\dot{\boldsymbol{\delta}}(t)=R\,\boldsymbol{\delta}(t)$. We expand $\boldsymbol{\delta}(t)$ in the eigenvectors with time-dependent coefficients,
\begin{equation*}
    \boldsymbol{\delta}(t) \;=\; \sum_{k=1}^{n} a_k(t)\,\vb v_k, \qquad a_k(t)=\ip{\vb v_k}{\boldsymbol{\delta}(t)} .
\end{equation*}
\emph{Step 2: decoupled equations for the coefficients.} Substituting into $\dot{\boldsymbol{\delta}}=R\boldsymbol{\delta}$ and using $R\vb v_k=\lambda_k\vb v_k$,
\begin{equation*}
    \sum_{k=1}^{n}\dot a_k(t)\,\vb v_k \;=\; \sum_{k=1}^{n}a_k(t)\,R\vb v_k \;=\; \sum_{k=1}^{n}\lambda_k\,a_k(t)\,\vb v_k .
\end{equation*}
Taking the inner product with $\vb v_m$ and using Eq.~\eqref{eq:orthonormal}, each coefficient obeys its own equation,
\begin{equation*}
    \dot a_m(t) \;=\; \lambda_m\,a_m(t),
\end{equation*}
for $m=1,\ldots,n$.

\emph{Step 3: solving the equations.} The solution is $a_m(t)=a_m(0)\,e^{\lambda_m t}$. At $t=0$, $a_m(0)=\ip{\vb v_m}{\vb p(\beta)-\bpi}=b_m(\beta)$, and $b_1(\beta)=0$. Hence
\begin{equation*}
    \boxed{\vb p(t)-\bpi \;=\; \sum_{k=2}^{n} b_k(\beta)\,e^{\lambda_k t}\,\vb v_k .}
\end{equation*}

\emph{Step 4: the squared distance.} The squared distance is
\begin{align*}
    D(\beta,t) \;&=\; \ip{\boldsymbol{\delta}(t)}{\boldsymbol{\delta}(t)} \\
    \;&=\; \sum_{k=2}^{n}\sum_{m=2}^{n} b_k(\beta)\,b_m(\beta)\,e^{(\lambda_k+\lambda_m)t}\,\ip{\vb v_k}{\vb v_m} \\
    \;&=\; \sum_{k=2}^{n}\sum_{m=2}^{n} b_k(\beta)\,b_m(\beta)\,e^{(\lambda_k+\lambda_m)t}\,\delta_{km} .
\end{align*}
Only the terms with $m=k$ survive, i.e., all cross terms vanish because of orthonormality, and
\begin{equation*}
    \boxed{D(\beta,t) \;=\; \sum_{k=2}^{n} b_k^2(\beta)\,e^{2\lambda_k t},}
\end{equation*}
which is Eq.~\eqref{eq:Dt}. For a distance which is not induced by this inner product, the cross terms $k\neq m$ do not vanish, and no such decomposition is available.

%%%%%%%%%%%%%%%%%%%%%%%%%%%%%%%%%%%%%%%%%%%%%%%%%%%%%%%%%%%%%%%%%%%%%%%%
\section{\label{app:proofs}Detailed proofs of the results of Sec.~\ref{sec:result}}
In this appendix, we give detailed proofs of Lemmas~\ref{lem:crossing}--\ref{lem:slope}, Corollaries~\ref{cor:tangent} and \ref{cor:coexist}, and Theorems~\ref{thm:main} and \ref{thm:slope}. Throughout, we consider a non-degenerate three-state system, $E_1<E_2<E_3$, whose rates satisfy detailed balance. For each result, we first write the statements $\sP$ and $\sQ$. Lemma~\ref{lem:crossing} and Theorems~\ref{thm:main} and \ref{thm:slope} are ``if and only if'' results, so we prove both $\sP\Rightarrow\sQ$ and $\sQ\Rightarrow\sP$. Lemmas~\ref{lem:critical} and \ref{lem:slope} and Corollaries~\ref{cor:tangent} and \ref{cor:coexist} are ``if--then'' results, so we prove $\sP\Rightarrow\sQ$.

%%%%%%%%%%%%%%%%%%%%%%%%%%%%%%%%%%%%%%%%%%%%%%%%%%%%%%%%%%%%%%%%%%%%%%%%
\subsection{\label{app:pf-crossing}Proof of Lemma~\ref{lem:crossing} (at most one crossing)}
Let $\beta_n,\beta_f\in S$ with $|\beta_f-\bb|>|\beta_n-\bb|$, where $S$ is $S_{\rm dir}$ or $S_{\rm inv}$.

\pfhead{Statements.}
\begin{itemize}
    \item[$\sP$:] Inequality~\eqref{eq:defmpemba}, $d\bigl(\vb p_f(t),\bpi\bigr)<d\bigl(\vb p_n(t),\bpi\bigr)$, holds for some $t>0$.
    \item[$\sQ$:] $\lambda_2\neq\lambda_3$ and $b_2^2(\beta_f)<b_2^2(\beta_n)$.
\end{itemize}
\pfhead{To prove:} $\sP\Leftrightarrow\sQ$, i.e., $\sP\Rightarrow\sQ$ and $\sQ\Rightarrow\sP$. We also prove the last part of the lemma: if $\sQ$ holds, the two distance curves cross exactly once, at the time $t^\ast$ of Eq.~\eqref{eq:tstar}, and inequality~\eqref{eq:defmpemba} holds for every $t>t^\ast$.

\pfhead{Preliminary steps (used in both directions).}

\emph{Step 1: difference of the squared distances.} We write $D_f(t)=D(\beta_f,t)$ and $D_n(t)=D(\beta_n,t)$ for the squared distances of the two systems. For a three-state system, Eq.~\eqref{eq:Dt} contains only the terms $k=2$ and $k=3$, so
\begin{align*}
    D_f(t) \;&=\; b_2^2(\beta_f)\,e^{2\lambda_2 t}+b_3^2(\beta_f)\,e^{2\lambda_3 t}, \\
    D_n(t) \;&=\; b_2^2(\beta_n)\,e^{2\lambda_2 t}+b_3^2(\beta_n)\,e^{2\lambda_3 t}.
\end{align*}
Subtracting the second equation from the first, we get
\begin{equation}\label{eq:delta}
    \delta(t)\equiv D_f(t)-D_n(t) \;=\; \alpha\,e^{2\lambda_2 t}+\gamma\,e^{2\lambda_3 t},
\end{equation}
where $\alpha=b_2^2(\beta_f)-b_2^2(\beta_n)$ and $\gamma=b_3^2(\beta_f)-b_3^2(\beta_n)$, as defined in Eq.~\eqref{eq:alphagamma}. In this notation, the second condition in $\sQ$ is $\alpha<0$.

\emph{Step 2: value at $t=0$.} Setting $t=0$ in Eq.~\eqref{eq:delta},
\begin{equation}\label{eq:delta0}
    \delta(0) \;=\; \alpha+\gamma \;=\; D_f(0)-D_n(0) \;>\; 0,
\end{equation}
where the inequality is Eq.~\eqref{eq:initial} of Appendix~\ref{app:temp}: the system which starts farther from the bath temperature is initially farther from equilibrium.

\emph{Step 3: from the squared distance to the distance.} Since $d=\sqrt{D}$ and the square root is strictly increasing on $[0,\infty)$,
\begin{align*}
    d\bigl(\vb p_f(t),\bpi\bigr)<d\bigl(\vb p_n(t),\bpi\bigr) &\iff D_f(t)<D_n(t) \\
    &\iff \delta(t)<0 .
\end{align*}
Hence $\sP$ is the same as: $\delta(t)<0$ for some $t>0$. In the same way, the two distance curves are equal at a time $t$ exactly when $\delta(t)=0$.

\pfhead{Proof of $\sP\Rightarrow\sQ$.} We assume $\sP$. By Step 3, there is a time $t_1>0$ with $\delta(t_1)<0$.

\emph{Step 4: the eigenvalues are distinct.} Suppose, on the contrary, that $\lambda_2=\lambda_3\equiv\lambda$. Then Eq.~\eqref{eq:delta} becomes
\begin{equation*}
    \delta(t) \;=\; (\alpha+\gamma)\,e^{2\lambda t} \;=\; \delta(0)\,e^{2\lambda t} \;>\; 0
\end{equation*}
for all $t\geq0$, by Eq.~\eqref{eq:delta0}. In particular, $\delta(t_1)>0$, which contradicts $\delta(t_1)<0$. Hence $\lambda_2\neq\lambda_3$.

\emph{Step 5: the slow overlap of the far system is smaller.} Since the eigenvalues are ordered as $\lambda_2\geq\lambda_3$, Step 4 gives $\lambda_2>\lambda_3$. We take out the factor $e^{2\lambda_3 t}$ from Eq.~\eqref{eq:delta}:
\begin{equation}\label{eq:delta_g}
    \delta(t) \;=\; e^{2\lambda_3 t}\,g(t), \qquad g(t)=\alpha\,e^{\kappa t}+\gamma,
\end{equation}
where $\kappa=2(\lambda_2-\lambda_3)>0$. Since $e^{2\lambda_3t}>0$, $\delta(t)$ and $g(t)$ have the same sign for every $t$. Hence $g(t_1)<0$, and $g(0)=\alpha+\gamma>0$ by Eq.~\eqref{eq:delta0}. Subtracting,
\begin{align*}
    g(t_1)-g(0) \;&=\; \bigl(\alpha\,e^{\kappa t_1}+\gamma\bigr)-\bigl(\alpha+\gamma\bigr) \\
    \;&=\; \alpha\,\bigl(e^{\kappa t_1}-1\bigr).
\end{align*}
The left-hand side is negative, because $g(t_1)<0<g(0)$. The factor $e^{\kappa t_1}-1$ is positive, because $\kappa>0$ and $t_1>0$. Hence $\alpha<0$, i.e., $b_2^2(\beta_f)<b_2^2(\beta_n)$.

Steps 4 and 5 together give $\sQ$. Hence $\sP\Rightarrow\sQ$ is proved.

\pfhead{Proof of $\sQ\Rightarrow\sP$.} We assume $\sQ$, i.e., $\lambda_2\neq\lambda_3$ and $\alpha<0$. Since $\lambda_2\geq\lambda_3$, we have $\lambda_2>\lambda_3$, so Eq.~\eqref{eq:delta_g} holds with $\kappa>0$.

\emph{Step 6: sign of $\gamma$.} Using $\alpha+\gamma>0$ from Eq.~\eqref{eq:delta0} and $\alpha<0$,
\begin{equation*}
    \gamma \;=\; (\alpha+\gamma)-\alpha \;>\; -\alpha \;=\; |\alpha| \;>\; 0 .
\end{equation*}

\emph{Step 7: $g$ vanishes exactly once.} The derivative of $g$ is
\begin{equation*}
    g'(t) \;=\; \alpha\,\kappa\,e^{\kappa t} \;<\; 0,
\end{equation*}
because $\alpha<0$ and $\kappa>0$. Hence $g$ is strictly decreasing. It starts from $g(0)=\alpha+\gamma>0$, and $g(t)\to-\infty$ as $t\to\infty$, because $\alpha<0$ and $e^{\kappa t}\to\infty$. Since $g$ is continuous, it vanishes at some time $t^\ast>0$, and since it is strictly decreasing, it vanishes only once.

\emph{Step 8: the crossover time.} Setting $g(t^\ast)=0$,
\begin{align*}
    \alpha\,e^{\kappa t^\ast}+\gamma \;&=\; 0 \\
    e^{\kappa t^\ast} \;&=\; -\frac{\gamma}{\alpha} \\
    t^\ast \;&=\; \frac{1}{\kappa}\ln\!\left(-\frac{\gamma}{\alpha}\right).
\end{align*}
Substituting $\kappa=2(\lambda_2-\lambda_3)$,
\begin{equation*}
    \boxed{t^\ast=\frac{1}{2(\lambda_2-\lambda_3)}\ln\!\left(-\frac{\gamma}{\alpha}\right)>0.}
\end{equation*}
This is positive because, by Step 6, $-\gamma/\alpha=\gamma/|\alpha|>1$, so the logarithm is positive.

\emph{Step 9: the inequality after $t^\ast$.} Since $g$ is strictly decreasing and $g(t^\ast)=0$, we have $g(t)<0$, and hence $\delta(t)<0$, for every $t>t^\ast$. By Step 3, inequality~\eqref{eq:defmpemba} holds for every $t>t^\ast$. In particular, it holds for some $t>0$, which is $\sP$. Hence $\sQ\Rightarrow\sP$ is proved.

\pfhead{Conclusion.} Both implications hold, so $\sP\Leftrightarrow\sQ$. When $\sQ$ holds, Steps 7--9 show that the two distance curves cross exactly once, at $t^\ast$, and that inequality~\eqref{eq:defmpemba} holds for every $t>t^\ast$. This proves Lemma~\ref{lem:crossing}.

%%%%%%%%%%%%%%%%%%%%%%%%%%%%%%%%%%%%%%%%%%%%%%%%%%%%%%%%%%%%%%%%%%%%%%%%
\subsection{\label{app:pf-critical}Proof of Lemma~\ref{lem:critical} (at most one critical point)}
Let $\vb c\in\mathbb R^3$, and let
\begin{equation*}
    f_{\vb c}(\beta)=\sum_i c_i\,p_i(\beta)=\frac{N(\beta)}{Z(\beta)}, \qquad N(\beta)=\sum_i c_i\,e^{-\beta E_i}.
\end{equation*}

\pfhead{Statements.}
\begin{itemize}
    \item[$\sP$:] The components $c_1,c_2,c_3$ of $\vb c$ are not all equal.
    \item[$\sQ$:] $f_{\vb c}'$ has at most one zero on $\mathbb R$, and at such a zero $f_{\vb c}'$ changes sign. Hence $f_{\vb c}$ has at most one critical point, and it is a strict local extremum.
\end{itemize}
\pfhead{To prove:} $\sP\Rightarrow\sQ$.

\pfhead{Proof of $\sP\Rightarrow\sQ$.} We assume $\sP$.

\emph{Step 1: derivative of $f_{\vb c}$.} By the quotient rule,
\begin{equation*}
    f_{\vb c}'(\beta) \;=\; \frac{N'(\beta)\,Z(\beta)-N(\beta)\,Z'(\beta)}{Z(\beta)^2},
\end{equation*}
with
\begin{equation*}
    N'(\beta)=-\sum_i c_iE_i\,e^{-\beta E_i},\qquad Z'(\beta)=-\sum_j E_j\,e^{-\beta E_j}.
\end{equation*}
Therefore, the numerator is
\begin{align*}
    N'Z-NZ' \;&=\; -\sum_{i,j}c_iE_i\,e^{-\beta(E_i+E_j)} \\
    &\quad\; +\sum_{i,j}c_iE_j\,e^{-\beta(E_i+E_j)} \\
    \;&=\; \sum_{i,j}c_i\,(E_j-E_i)\,e^{-\beta(E_i+E_j)}.
\end{align*}
The terms with $i=j$ vanish. For $i<j$, we collect the term $(i,j)$ with the term $(j,i)$, which has the same exponential:
\begin{equation*}
    c_i(E_j-E_i)+c_j(E_i-E_j) \;=\; (c_i-c_j)(E_j-E_i) \;\equiv\; C_{ij}.
\end{equation*}
Hence
\begin{equation}\label{eq:fprime}
    f_{\vb c}'(\beta)=\frac{1}{Z^2}\sum_{i<j}C_{ij}\,e^{-\beta(E_i+E_j)},
\end{equation}
with $C_{ij}=(c_i-c_j)(E_j-E_i)$.
For three states, the sum has three terms:
\begin{align*}
    Z^2 f_{\vb c}'(\beta) \;=\;\; &C_{12}\,e^{-\beta(E_1+E_2)}+C_{13}\,e^{-\beta(E_1+E_3)} \\
    &+C_{23}\,e^{-\beta(E_2+E_3)}.
\end{align*}

\emph{Step 2: taking out a common factor.} We use
\begin{align*}
    e^{-\beta(E_1+E_2)} \;&=\; e^{-\beta(E_1+E_3)}\,e^{\beta(E_3-E_2)} \\
    \;&=\; e^{-\beta(E_1+E_3)}\,e^{\beta\Delta_{32}}, \\
    e^{-\beta(E_2+E_3)} \;&=\; e^{-\beta(E_1+E_3)}\,e^{-\beta(E_2-E_1)} \\
    \;&=\; e^{-\beta(E_1+E_3)}\,e^{-\beta\Delta_{21}}.
\end{align*}
Substituting these into Step 1,
\begin{equation}\label{eq:fh}
    f_{\vb c}'(\beta)=\frac{e^{-\beta(E_1+E_3)}}{Z^2}\,h(\beta),
\end{equation}
where
\begin{equation}\label{eq:h}
    h(\beta)=C_{12}\,e^{\beta\Delta_{32}}+C_{13}+C_{23}\,e^{-\beta\Delta_{21}}.
\end{equation}
The prefactor $e^{-\beta(E_1+E_3)}/Z^2$ is positive, so $f_{\vb c}'$ and $h$ have the same zeros and the same sign for every $\beta$. It is therefore enough to study $h$.

\emph{Step 3: signs of the coefficients.} For $i<j$, $E_j-E_i>0$, so the sign of $C_{ij}$ is the sign of $c_i-c_j$. Moreover,
\begin{equation}\label{eq:c13}
    c_1-c_3 \;=\; (c_1-c_2)+(c_2-c_3).
\end{equation}

\emph{Step 4, case (a): $C_{12}C_{23}\geq0$.} Then $c_1-c_2$ and $c_2-c_3$ do not have opposite signs. Suppose both are non-negative. By Eq.~\eqref{eq:c13}, $c_1-c_3\geq0$. If $c_1-c_3=0$, then both $c_1-c_2$ and $c_2-c_3$ vanish, i.e., $c_1=c_2=c_3$, which is excluded by $\sP$. Hence $c_1-c_3>0$, i.e., $C_{13}>0$, and
\begin{equation*}
    h(\beta) \;=\; \underbrace{C_{12}\,e^{\beta\Delta_{32}}}_{\geq0}+\underbrace{C_{13}}_{>0}+\underbrace{C_{23}\,e^{-\beta\Delta_{21}}}_{\geq0} \;>\; 0
\end{equation*}
for all $\beta$. If both are non-positive, the same argument gives $h(\beta)<0$ for all $\beta$. In either case, $h$ has no zero, so $f_{\vb c}'$ has no zero, and $f_{\vb c}$ is strictly monotone on $\mathbb R$.

\emph{Step 5, case (b): $C_{12}C_{23}<0$.} Differentiating Eq.~\eqref{eq:h},
\begin{equation}\label{eq:hprime}
    h'(\beta)=C_{12}\Delta_{32}\,e^{\beta\Delta_{32}}-C_{23}\Delta_{21}\,e^{-\beta\Delta_{21}}.
\end{equation}
If $C_{12}>0$ and $C_{23}<0$, both terms in Eq.~\eqref{eq:hprime} are positive, so $h'(\beta)>0$ for all $\beta$. If $C_{12}<0$ and $C_{23}>0$, both terms are negative, so $h'(\beta)<0$ for all $\beta$. In either case, $h$ is strictly monotone on $\mathbb R$, so it has at most one zero, $\beta_0$. If $\beta_0$ exists, $h$ is negative on one side of $\beta_0$ and positive on the other, i.e., $h$ changes sign at $\beta_0$.

\emph{Step 6: conclusion.} Cases (a) and (b) cover all possibilities. By Steps 4 and 5, $f_{\vb c}'$ has at most one zero on $\mathbb R$, and at such a zero $f_{\vb c}'$ changes sign. By the first-derivative test, a critical point at which the derivative changes sign is a strict local extremum. Hence $f_{\vb c}$ has at most one critical point, and it is a strict local extremum. This is $\sQ$, so $\sP\Rightarrow\sQ$ is proved. In particular, $f_{\vb c}$ has no saddle point. This proves Lemma~\ref{lem:critical}.

%%%%%%%%%%%%%%%%%%%%%%%%%%%%%%%%%%%%%%%%%%%%%%%%%%%%%%%%%%%%%%%%%%%%%%%%
\subsection{\label{app:pf-tangent}Proof of Corollary~\ref{cor:tangent} (tangent of the quasistatic locus)}
\pfhead{Statements.}
\begin{itemize}
    \item[$\sP$:] $\vb u\in\mathcal T$ is a given non-zero vector.
    \item[$\sQ$:] $\vb p'(\beta)\in\mathcal T$ is parallel to $\vb u$ for at most one $\beta\in\mathbb R$.
\end{itemize}
\pfhead{To prove:} $\sP\Rightarrow\sQ$.

\pfhead{Proof of $\sP\Rightarrow\sQ$.} We assume $\sP$.

\emph{Step 1: the tangent lies in $\mathcal T$ and is non-zero.} Since $\sum_ip_i(\beta)=1$ for every $\beta$, differentiating gives $\sum_ip_i'(\beta)=0$, so $\vb p'(\beta)\in\mathcal T$. Moreover, $\vb p'(\beta)\neq\vb0$: differentiating $p_i=e^{-\beta E_i}/Z$ gives $p_i'=p_i\bigl(\langle E\rangle_\beta-E_i\bigr)$, and these cannot all vanish, because the $E_i$ are not all equal.

\emph{Step 2: a test for parallel vectors.} Since $\mathcal T$ is a plane, we can choose a non-zero $\vb w\in\mathcal T$ with $\ip{\vb w}{\vb u}=0$ (for example, by the Gram--Schmidt procedure). Then $\vb u$ and $\vb w$ form an orthogonal basis of $\mathcal T$, and any $\vb x\in\mathcal T$ can be written as $\vb x=a\,\vb u+b\,\vb w$. Taking the inner product with $\vb w$,
\begin{equation}\label{eq:wx}
    \ip{\vb w}{\vb x} \;=\; a\,\ip{\vb w}{\vb u}+b\,\ip{\vb w}{\vb w} \;=\; b\,\nrm{\vb w}^2 .
\end{equation}
We claim that, for non-zero $\vb x\in\mathcal T$,
\begin{equation}\label{eq:paralleltest}
    \vb x\parallel\vb u \iff \ip{\vb w}{\vb x}=0 .
\end{equation}
\begin{itemize}
    \item[($\Rightarrow$)] If $\vb x\parallel\vb u$, then $\vb x=a\,\vb u$, i.e., $b=0$, and Eq.~\eqref{eq:wx} gives $\ip{\vb w}{\vb x}=0$.
    \item[($\Leftarrow$)] If $\ip{\vb w}{\vb x}=0$, then Eq.~\eqref{eq:wx} gives $b\,\nrm{\vb w}^2=0$. Since $\vb w\neq\vb0$, $b=0$, so $\vb x=a\,\vb u$, i.e., $\vb x\parallel\vb u$.
\end{itemize}

\emph{Step 3: the test as the derivative of an average.} Taking $\vb x=\vb p'(\beta)$,
\begin{align*}
    \ip{\vb w}{\vb p'(\beta)} \;&=\; \sum_i\frac{w_i\,p_i'(\beta)}{\pi_i}
    \;=\; \frac{d}{d\beta}\sum_i\frac{w_i}{\pi_i}\,p_i(\beta) \\
    \;&=\; f_{\vb c}'(\beta), \qquad c_i=\frac{w_i}{\pi_i}.
\end{align*}

\emph{Step 4: the components of $\vb c$ are not all equal.} Indeed, if $c_i=c$ for all $i$, then $w_i=c\,\pi_i$ and $\sum_iw_i=c$; since $\vb w\in\mathcal T$, $c=0$, i.e., $\vb w=\vb0$, which is excluded.

\emph{Step 5: conclusion.} By Step 4 and Lemma~\ref{lem:critical}, $f_{\vb c}'$ has at most one zero on $\mathbb R$. By Step 3 and Eq.~\eqref{eq:paralleltest}, $\vb p'(\beta)\parallel\vb u$ exactly at the zeros of $f_{\vb c}'$, i.e., for at most one $\beta\in\mathbb R$. This is $\sQ$, so $\sP\Rightarrow\sQ$ is proved. This proves Corollary~\ref{cor:tangent}.

%%%%%%%%%%%%%%%%%%%%%%%%%%%%%%%%%%%%%%%%%%%%%%%%%%%%%%%%%%%%%%%%%%%%%%%%
\subsection{\label{app:pf-main}Proof of Theorem~\ref{thm:main} (necessary and sufficient condition)}
Theorem~\ref{thm:main} contains two ``if and only if'' statements, Eq.~\eqref{eq:thm-dir} for the direct effect and Eq.~\eqref{eq:thm-inv} for the inverse effect. We write both of them with one set $S$, where $S=S_{\rm dir}=(0,\bb)$ for the direct effect and $S=S_{\rm inv}=(\bb,\infty)$ for the inverse effect.

\pfhead{Statements.}
\begin{itemize}
    \item[$\sP_S$:] The system exhibits the Markovian Mpemba effect on $S$ (Definition~\ref{def:mpemba}).
    \item[$\sQ_S$:] $\lambda_2\neq\lambda_3$, and $b_2'$ has a zero $\beta_{\ast}$ with $\beta_{\ast}\in S$.
\end{itemize}
For $S=S_{\rm dir}$, $\sQ_S$ is ``$\lambda_2\neq\lambda_3$ and $0<\beta_{\ast}<\bb$''. For $S=S_{\rm inv}$, $\sQ_S$ is ``$\lambda_2\neq\lambda_3$ and $\beta_{\ast}>\bb$''.

\pfhead{To prove:} $\sP_S\Leftrightarrow\sQ_S$ for each of the two choices of $S$, i.e., $\sP_S\Rightarrow\sQ_S$ and $\sQ_S\Rightarrow\sP_S$.

\pfhead{Preliminary steps (used in both directions).}

\emph{Step 1: properties of $b_2$.} By Eq.~\eqref{eq:overlaps}, $b_2(\beta)=f_{\vb c}(\beta)$ with $\vb c=\vb c^{(2)}$, whose components are not all equal (Appendix~\ref{app:spec-notequal}). Hence, by Lemma~\ref{lem:critical}, $b_2'$ has at most one zero $\beta_{\ast}$ on $\mathbb R$, and $b_2'$ changes sign there. Also, $b_2$ is a smooth function of $\beta$, and $b_2(\bb)=0$ (Appendix~\ref{app:spec-bath}). Finally, if $\vb v_2$ is a normalised eigenvector, so is $-\vb v_2$. Replacing $\vb v_2$ by $-\vb v_2$ changes $b_2$ to $-b_2$, but it does not change $|b_2|$ or $\beta_{\ast}$. We may therefore choose the overall sign of $b_2$ as we like.

\emph{Step 2: reduction to $b_2$.} Consider the condition
\begin{equation}\label{eq:reduced}
\begin{split}
    &\exists\ \beta_n,\beta_f\in S \text{ with } |\beta_f-\bb|>|\beta_n-\bb| \\
    &\text{such that } |b_2(\beta_f)|<|b_2(\beta_n)| .
\end{split}
\end{equation}
We claim that
\begin{equation}\label{eq:reduction}
    \sP_S \iff \lambda_2\neq\lambda_3\ \text{ and condition~\eqref{eq:reduced} holds.}
\end{equation}
\begin{itemize}
    \item[($\Rightarrow$)] If $\sP_S$ holds, then, by Definition~\ref{def:mpemba}, there are $\beta_n,\beta_f\in S$ with $|\beta_f-\bb|>|\beta_n-\bb|$ for which inequality~\eqref{eq:defmpemba} holds at some $t>0$. By Lemma~\ref{lem:crossing}, $\lambda_2\neq\lambda_3$ and $b_2^2(\beta_f)<b_2^2(\beta_n)$, i.e., $|b_2(\beta_f)|<|b_2(\beta_n)|$.
    \item[($\Leftarrow$)] If $\lambda_2\neq\lambda_3$ and $\beta_n,\beta_f$ are as in condition~\eqref{eq:reduced}, then $b_2^2(\beta_f)<b_2^2(\beta_n)$. By Lemma~\ref{lem:crossing}, inequality~\eqref{eq:defmpemba} holds for some $t>0$, which is $\sP_S$.
\end{itemize}

\pfhead{Proof of $\sP_S\Rightarrow\sQ_S$ (the condition is necessary).} We assume $\sP_S$.

\emph{Step 3: what $\sP_S$ gives.} By Eq.~\eqref{eq:reduction}, $\lambda_2\neq\lambda_3$, which is the first part of $\sQ_S$, and there is a pair $\beta_n,\beta_f\in S$ with
\begin{equation}\label{eq:pairS}
    |\beta_f-\bb|>|\beta_n-\bb|, \qquad |b_2(\beta_f)|<|b_2(\beta_n)| .
\end{equation}
It remains to show that $b_2'$ has a zero in $S$. We show this by contradiction.

\emph{Step 4: assuming that there is no zero in $S$.} Suppose that $b_2'$ has no zero in the open interval $S$. Since $b_2'$ is continuous, it has a fixed sign on $S$. By Step 1, we may choose the sign of $b_2$ such that $b_2'>0$ on $S$. Then $b_2$ is strictly increasing in $\beta$ on $S$ and, by continuity, on $S\cup\{\bb\}$.

\emph{Step 5: the inverse case, $S=(\bb,\infty)$.} Here ``farther from $\bb$'' means ``larger $\beta$'', so $\bb<\beta_n<\beta_f$. Since $b_2$ is strictly increasing and $b_2(\bb)=0$,
\begin{equation*}
    0 \;=\; b_2(\bb) \;<\; b_2(\beta_n) \;<\; b_2(\beta_f),
\end{equation*}
so $|b_2(\beta_f)|>|b_2(\beta_n)|$.

\emph{Step 6: the direct case, $S=(0,\bb)$.} Here ``farther from $\bb$'' means ``smaller $\beta$'', so $\beta_f<\beta_n<\bb$. Since $b_2$ is strictly increasing and $b_2(\bb)=0$,
\begin{equation*}
    b_2(\beta_f) \;<\; b_2(\beta_n) \;<\; b_2(\bb) \;=\; 0,
\end{equation*}
so again $|b_2(\beta_f)|>|b_2(\beta_n)|$.

\emph{Step 7: contradiction.} In both cases, $|b_2(\beta_f)|>|b_2(\beta_n)|$, which contradicts Eq.~\eqref{eq:pairS}. Hence $b_2'$ has a zero in $S$. By Step 1, $b_2'$ has at most one zero on $\mathbb R$, so this zero is $\beta_{\ast}$, and $\beta_{\ast}\in S$. Together with $\lambda_2\neq\lambda_3$ from Step 3, this is $\sQ_S$. Hence $\sP_S\Rightarrow\sQ_S$ is proved.

\pfhead{Proof of $\sQ_S\Rightarrow\sP_S$ (the condition is sufficient).} We assume $\sQ_S$, i.e., $\lambda_2\neq\lambda_3$ and $\beta_{\ast}\in S$. By Eq.~\eqref{eq:reduction}, it is enough to find one pair $\beta_n,\beta_f\in S$ that satisfies condition~\eqref{eq:reduced}.

\emph{Step 8: $b_2(\beta_{\ast})\neq0$.} Since $\beta_{\ast}\in S$, we have $\beta_{\ast}\neq\bb$. By Step 1, $\beta_{\ast}$ is the only zero of $b_2'$, so $b_2'$ has no zero strictly between $\bb$ and $\beta_{\ast}$. Being continuous, $b_2'$ has a fixed sign there, so $b_2$ is strictly monotone on the closed interval between $\bb$ and $\beta_{\ast}$. As $b_2(\bb)=0$, this gives $b_2(\beta_{\ast})\neq0$. By Step 1, we may choose the sign of $b_2$ such that $b_2(\beta_{\ast})>0$.

\emph{Step 9: the inverse case, $S=(\bb,\infty)$.} Here $\beta_{\ast}>\bb$. Since $b_2(\bb)=0<b_2(\beta_{\ast})$, $b_2$ increases on $[\bb,\beta_{\ast}]$, i.e., $b_2'>0$ on $(\bb,\beta_{\ast})$. Since $b_2'$ changes sign at $\beta_{\ast}$ and has no other zero, $b_2'<0$ on $(\beta_{\ast},\infty)$, i.e., $b_2$ decreases strictly for $\beta>\beta_{\ast}$. We choose
\begin{equation*}
    \beta_n=\beta_{\ast}, \qquad \beta_f=\beta_{\ast}+\epsilon ,
\end{equation*}
with $\epsilon>0$ small enough that $b_2(\beta_f)>0$. This is possible by continuity, since $b_2(\beta_{\ast})>0$. Then $\beta_n,\beta_f\in S$, $\beta_f$ is farther from $\bb$ than $\beta_n$, and
\begin{equation*}
    0 \;<\; b_2(\beta_f) \;<\; b_2(\beta_{\ast}) \;=\; b_2(\beta_n),
\end{equation*}
so $|b_2(\beta_f)|<|b_2(\beta_n)|$. Condition~\eqref{eq:reduced} holds.

\emph{Step 10: the direct case, $S=(0,\bb)$.} Here $0<\beta_{\ast}<\bb$. Since $b_2(\beta_{\ast})>0=b_2(\bb)$, $b_2$ decreases on $[\beta_{\ast},\bb]$, i.e., $b_2'<0$ on $(\beta_{\ast},\bb)$. Since $b_2'$ changes sign at $\beta_{\ast}$ and has no other zero, $b_2'>0$ on $(0,\beta_{\ast})$, i.e., $b_2$ decreases strictly as $\beta$ decreases below $\beta_{\ast}$. We choose
\begin{equation*}
    \beta_n=\beta_{\ast}, \qquad \beta_f=\beta_{\ast}-\epsilon ,
\end{equation*}
with $0<\epsilon<\beta_{\ast}$ small enough that $b_2(\beta_f)>0$, which is again possible by continuity. Then $\beta_n,\beta_f\in S$, $\beta_f$ is farther from $\bb$ than $\beta_n$, and
\begin{equation*}
    0 \;<\; b_2(\beta_f) \;<\; b_2(\beta_{\ast}) \;=\; b_2(\beta_n),
\end{equation*}
so $|b_2(\beta_f)|<|b_2(\beta_n)|$. Condition~\eqref{eq:reduced} holds.

\emph{Step 11: conclusion of this direction.} In both cases, $\lambda_2\neq\lambda_3$ and condition~\eqref{eq:reduced} holds. By Eq.~\eqref{eq:reduction}, the effect is present on $S$, which is $\sP_S$. Hence $\sQ_S\Rightarrow\sP_S$ is proved.

\pfhead{Conclusion.} Both implications hold, so $\sP_S\Leftrightarrow\sQ_S$. Taking $S=S_{\rm dir}=(0,\bb)$ gives Eq.~\eqref{eq:thm-dir}, and taking $S=S_{\rm inv}=(\bb,\infty)$ gives Eq.~\eqref{eq:thm-inv}. This proves Theorem~\ref{thm:main}.

\emph{Remark on the pairs of temperatures.} In the direct case, Step 10 shows that $b_2'$ has a fixed sign on $(0,\beta_{\ast})$ and $b_2(\beta_{\ast})\neq0$, so $|b_2|$ decreases strictly as $\beta$ decreases below $\beta_{\ast}$, i.e., as $T$ increases above $T_{\ast}=1/k_B\beta_{\ast}$ (as long as $b_2$ does not vanish). In the example of Sec.~\ref{sec:example}, $|b_2|$ stays positive for $T>T_{\ast}$ [Fig.~\ref{fig:threelevel}(a)], so every pair $T_{\ast}\leq T_w<T_h$ satisfies Eq.~\eqref{eq:crosscond}.

%%%%%%%%%%%%%%%%%%%%%%%%%%%%%%%%%%%%%%%%%%%%%%%%%%%%%%%%%%%%%%%%%%%%%%%%
\subsection{\label{app:pf-coexist}Proof of Corollary~\ref{cor:coexist} (no coexistence)}
The transition rates are given and fixed.

\pfhead{Statements.}
\begin{itemize}
    \item[$\sP$:] The system exhibits the direct Mpemba effect.
    \item[$\sQ$:] The system does not exhibit the inverse Mpemba effect.
\end{itemize}
\pfhead{To prove:} $\sP\Rightarrow\sQ$. This is the same as saying that the two effects are never present together, i.e., that at most one of them is present.

\pfhead{Proof of $\sP\Rightarrow\sQ$.} We assume $\sP$.

\emph{Step 1: position of the zero of $b_2'$.} By Theorem~\ref{thm:main} for the direct effect, $b_2'$ has a zero $\beta_{\ast}$ with $0<\beta_{\ast}<\bb$.

\emph{Step 2: there is no other zero.} By Lemma~\ref{lem:critical}, $b_2'$ has at most one zero on $\mathbb R$. Hence $\beta_{\ast}$ is its only zero, and $b_2'$ has no zero in $(\bb,\infty)$.

\emph{Step 3: conclusion.} By Theorem~\ref{thm:main} for the inverse effect, the inverse effect requires a zero of $b_2'$ in $(\bb,\infty)$. By Step 2, there is no such zero, so the inverse effect is absent, which is $\sQ$. Hence $\sP\Rightarrow\sQ$ is proved.

The contrapositive, not $\sQ\Rightarrow$ not $\sP$, says that if the inverse effect is present, then the direct effect is absent. Hence, for given transition rates, at most one of the two effects is present. This proves Corollary~\ref{cor:coexist}.

%%%%%%%%%%%%%%%%%%%%%%%%%%%%%%%%%%%%%%%%%%%%%%%%%%%%%%%%%%%%%%%%%%%%%%%%
\subsection{\label{app:pf-slope}Proof of Lemma~\ref{lem:slope} (slope of the quasistatic locus)}
\pfhead{Statements.}
\begin{itemize}
    \item[$\sP$:] The system is a non-degenerate three-state system, $E_1<E_2<E_3$, i.e., $\Delta_{21}>0$ and $\Delta_{32}>0$, and $s(\beta)=\sigma\bigl(\vb p'(\beta)\bigr)$ is the slope of the tangent to its quasistatic locus.
    \item[$\sQ$:] On $[0,\infty)$, $s(\beta)$ is continuous, positive, and strictly decreasing, with $s(0)=(1+2r)/\sqrt3$ and $s(\beta)\to0$ as $\beta\to\infty$.
\end{itemize}
\pfhead{To prove:} $\sP\Rightarrow\sQ$.

\pfhead{Proof of $\sP\Rightarrow\sQ$.} We assume $\sP$.

\emph{Step 1: the slope of a vector in $\mathcal T$.} The coordinates~\eqref{eq:coords} are affine in $\vb p$, so a vector $\vb u\in\mathcal T$ (a difference of probability vectors, or a derivative of one) has components
\begin{equation*}
    u_x=\frac{u_2-u_1}{\sqrt2}, \qquad u_y=\frac{3u_3}{\sqrt6},
\end{equation*}
in the triangle; the constant $-1$ in $y$ drops out. Its slope is
\begin{align*}
    \sigma(\vb u)&=\frac{u_y}{u_x}=\frac{3u_3/\sqrt6}{(u_2-u_1)/\sqrt2} \\
    &=\frac{3\sqrt2}{\sqrt6}\,\frac{u_3}{u_2-u_1}=\frac{\sqrt3\,u_3}{u_2-u_1}.
\end{align*}
The linear map $\vb u\mapsto(u_x,u_y)$ is one-to-one on $\mathcal T$: if $u_x=u_y=0$, then $u_3=0$ and $u_1=u_2$, and $\sum_iu_i=0$ gives $u_1=u_2=0$.

\emph{Step 2: parallel vectors and slopes.} We claim that, for two non-zero vectors $\vb u,\vb w\in\mathcal T$ which are not vertical ($u_x\neq0$, $w_x\neq0$),
\begin{equation}\label{eq:parallelslope}
    \vb u\parallel\vb w \iff \sigma(\vb u)=\sigma(\vb w).
\end{equation}
\begin{itemize}
    \item[($\Rightarrow$)] If $\vb u=a\,\vb w$ with $a\neq0$, then $u_x=a\,w_x$ and $u_y=a\,w_y$, so $\sigma(\vb u)=u_y/u_x=w_y/w_x=\sigma(\vb w)$.
    \item[($\Leftarrow$)] If $\sigma(\vb u)=\sigma(\vb w)=\sigma_0$, then $u_y=\sigma_0u_x$ and $w_y=\sigma_0w_x$. With $a=u_x/w_x$, we get $u_x=a\,w_x$ and $u_y=\sigma_0\,a\,w_x=a\,w_y$. Hence $\vb u$ and $a\,\vb w$ have the same components in the triangle. Since the map is one-to-one, $\vb u=a\,\vb w$, i.e., $\vb u\parallel\vb w$.
\end{itemize}
A vertical vector ($u_x=0$) can be parallel only to another vertical vector, because $\vb u=a\,\vb w$ with $a\neq0$ gives $u_x=0$ exactly when $w_x=0$.

\emph{Step 3: the tangent vector.} Differentiating $p_i(\beta)=e^{-\beta E_i}/Z(\beta)$ with respect to $\beta$ and using $Z'/Z=-\langle E\rangle_\beta$,
\begin{equation*}
    p_i'(\beta) \;=\; -E_i\,p_i-p_i\,\frac{Z'}{Z} \;=\; p_i\bigl(\langle E\rangle_\beta-E_i\bigr).
\end{equation*}
Hence the slope of the tangent is
\begin{equation}\label{eq:sbeta}
    s(\beta)=\frac{\sqrt3\,p_3'(\beta)}{p_2'(\beta)-p_1'(\beta)}.
\end{equation}

\emph{Step 4: $s$ is positive and continuous for $\beta\geq0$.} Since $\langle E\rangle_\beta$ is an average of $E_1<E_2<E_3$ with positive weights, $E_1<\langle E\rangle_\beta<E_3$. Hence
\begin{align*}
    p_1'&=p_1\bigl(\langle E\rangle_\beta-E_1\bigr)>0, \\
    p_3'&=p_3\bigl(\langle E\rangle_\beta-E_3\bigr)<0.
\end{align*}
For $\beta\geq0$, $p_1/p_2=e^{\beta\Delta_{21}}\geq1$, so $p_1\geq p_2$. We now show that $p_1'>p_2'$.
\begin{itemize}
    \item If $\langle E\rangle_\beta\leq E_2$, then $p_2'=p_2(\langle E\rangle_\beta-E_2)\leq0<p_1'$.
    \item If $\langle E\rangle_\beta>E_2$, then
    \begin{align*}
        p_1' \;&=\; p_1\bigl(\langle E\rangle_\beta-E_1\bigr) \;\geq\; p_2\bigl(\langle E\rangle_\beta-E_1\bigr) \\
        \;&>\; p_2\bigl(\langle E\rangle_\beta-E_2\bigr) \;=\; p_2'.
    \end{align*}
\end{itemize}
Thus the denominator of Eq.~\eqref{eq:sbeta} is negative, and the numerator is also negative. Therefore $s(\beta)$ is finite, positive, and continuous for $\beta\geq0$.

\emph{Step 5: an explicit formula.} Multiplying $p_i'$ by $Z^2$,
\begin{align*}
    Z^2p_i' \;&=\; e^{-\beta E_i}\sum_j (E_j-E_i)\,e^{-\beta E_j} \\
    \;&=\; \sum_j (E_j-E_i)\,e^{-\beta(E_i+E_j)}.
\end{align*}
Writing this out for the components we need,
\begin{align*}
    Z^2p_3' \;=\;\; &-(\Delta_{21}+\Delta_{32})\,e^{-\beta(E_1+E_3)} \\
    &-\Delta_{32}\,e^{-\beta(E_2+E_3)}, \\
    Z^2(p_2'-p_1') \;=\;\; &-2\Delta_{21}\,e^{-\beta(E_1+E_2)} \\
    &-(\Delta_{21}+\Delta_{32})\,e^{-\beta(E_1+E_3)} \\
    &+\Delta_{32}\,e^{-\beta(E_2+E_3)}.
\end{align*}
Dividing both by $e^{-\beta(E_1+E_2)}$ and using $E_3-E_2=\Delta_{32}$ and $E_3-E_1=\Delta_{21}+\Delta_{32}$, Eq.~\eqref{eq:sbeta} becomes
\begin{equation}\label{eq:sexplicit}
    s(\beta)=\sqrt3\,\frac{A(\beta)}{B(\beta)},
\end{equation}
where we have also multiplied the numerator and denominator by $-1$, and
\begin{align*}
    A(\beta) \;&=\; (\Delta_{21}+\Delta_{32})\,e^{-\beta\Delta_{32}}+\Delta_{32}\,e^{-\beta(\Delta_{21}+\Delta_{32})}, \\
    B(\beta) \;&=\; 2\Delta_{21}+(\Delta_{21}+\Delta_{32})\,e^{-\beta\Delta_{32}} \\
    &\quad\; -\Delta_{32}\,e^{-\beta(\Delta_{21}+\Delta_{32})}.
\end{align*}

\emph{Step 6: the two limits.} At $\beta=0$, all exponentials equal one, so $A(0)=\Delta_{21}+2\Delta_{32}$ and $B(0)=3\Delta_{21}$. With $r=\Delta_{32}/\Delta_{21}$, this gives
\begin{equation*}
    s(0)=\sqrt3\,\frac{\Delta_{21}+2\Delta_{32}}{3\Delta_{21}}=\frac{1+2r}{\sqrt3}.
\end{equation*}
As $\beta\to\infty$, all exponentials go to zero, so $A(\beta)\to0$ and $B(\beta)\to2\Delta_{21}\neq0$. Hence $s(\beta)\to0$.

\emph{Step 7: strict decrease.} Let $\sigma_0$ be any real number, and let $\vb u\in\mathcal T$ be a non-zero vector with slope $\sigma_0$. By Eq.~\eqref{eq:parallelslope}, $s(\beta)=\sigma_0$ if and only if $\vb p'(\beta)\parallel\vb u$. By Corollary~\ref{cor:tangent}, this happens for at most one $\beta$. Hence $s$ takes each value at most once on $[0,\infty)$, i.e., $s$ is one-to-one. A continuous one-to-one function on an interval is strictly monotone. If $s$ were increasing, we would have $s(\beta)>s(0)>0$ for all $\beta>0$, which contradicts $s(\beta)\to0$. Therefore $s$ is strictly decreasing on $[0,\infty)$, from $s(0)=(1+2r)/\sqrt3$ towards $0$, without reaching $0$.

\emph{Step 8: conclusion.} Steps 4, 6, and 7 together give $\sQ$, so $\sP\Rightarrow\sQ$ is proved. This proves Lemma~\ref{lem:slope}.

%%%%%%%%%%%%%%%%%%%%%%%%%%%%%%%%%%%%%%%%%%%%%%%%%%%%%%%%%%%%%%%%%%%%%%%%
\subsection{\label{app:pf-slopethm}Proof of Theorem~\ref{thm:slope} (slope criterion)}
Throughout this proof, $\lambda_2\neq\lambda_3$, and the initial temperatures are positive, as assumed in the theorem. Theorem~\ref{thm:slope} contains three ``if and only if'' statements, so there are three pairs of statements.

\pfhead{Statements.}
\begin{itemize}
    \item[$\sP_{\rm dir}$:] The system exhibits the direct Mpemba effect.
    \item[$\sQ_{\rm dir}$:] $s(\bb)<\sigma(\vb v_3)<\dfrac{1+2r}{\sqrt3}$.
    \item[$\sP_{\rm inv}$:] The system exhibits the inverse Mpemba effect.
    \item[$\sQ_{\rm inv}$:] $0<\sigma(\vb v_3)<s(\bb)$.
    \item[$\sP_{\rm any}$:] The system exhibits the Mpemba effect of either type.
    \item[$\sQ_{\rm any}$:] $0<\sigma(\vb v_3)<\dfrac{1+2r}{\sqrt3}$ and $\sigma(\vb v_3)\neq s(\bb)$.
\end{itemize}
\pfhead{To prove:} $\sP_{\rm dir}\Leftrightarrow\sQ_{\rm dir}$, $\sP_{\rm inv}\Leftrightarrow\sQ_{\rm inv}$, and $\sP_{\rm any}\Leftrightarrow\sQ_{\rm any}$. For each of them, we prove $\sP\Rightarrow\sQ$ and $\sQ\Rightarrow\sP$.

\pfhead{Preliminary steps (used in both directions).}

\emph{Step 1: the tangent in the eigenvector basis.} Since $\vb p'(\beta)\in\mathcal T$ and $\vb v_2,\vb v_3$ form an orthonormal basis of $\mathcal T$,
\begin{equation*}
    \vb p'(\beta)=\ip{\vb v_2}{\vb p'(\beta)}\,\vb v_2+\ip{\vb v_3}{\vb p'(\beta)}\,\vb v_3 .
\end{equation*}
Since $\bpi$ does not depend on $\beta$,
\begin{equation*}
    \ip{\vb v_k}{\vb p'(\beta)}=\frac{d}{d\beta}\ip{\vb v_k}{\vb p(\beta)-\bpi}=b_k'(\beta),
\end{equation*}
so $\vb p'(\beta)=b_2'(\beta)\,\vb v_2+b_3'(\beta)\,\vb v_3$, which is Eq.~\eqref{eq:Pprime}.

\emph{Step 2: the tangency condition.} We prove Eq.~\eqref{eq:tangency}, i.e., for every $\beta$, $b_2'(\beta)=0$ if and only if $\vb p'(\beta)\parallel\vb v_3$.
\begin{itemize}
    \item[($\Rightarrow$)] If $b_2'(\beta)=0$, then $\vb p'(\beta)=b_3'(\beta)\,\vb v_3$ by Step 1. This vector is non-zero (Appendix~\ref{app:pf-tangent}, Step 1), so $\vb p'(\beta)\parallel\vb v_3$.
    \item[($\Leftarrow$)] If $\vb p'(\beta)=a\,\vb v_3$, then $b_2'(\beta)=\ip{\vb v_2}{\vb p'(\beta)}=a\,\ip{\vb v_2}{\vb v_3}=0$.
\end{itemize}

\emph{Step 3: the tangency condition in terms of slopes.} We claim that, for $\beta>0$,
\begin{equation}\label{eq:b2zero_slope}
    b_2'(\beta)=0 \iff s(\beta)=\sigma(\vb v_3).
\end{equation}
By Lemma~\ref{lem:slope}, $s(\beta)$ is finite for $\beta\geq0$, so $\vb p'(\beta)$ is not vertical.
\begin{itemize}
    \item[($\Rightarrow$)] If $b_2'(\beta)=0$, then $\vb p'(\beta)\parallel\vb v_3$ by Step 2. Hence $\vb v_3$ is not vertical either, $\sigma(\vb v_3)$ is defined, and Eq.~\eqref{eq:parallelslope} gives $s(\beta)=\sigma(\vb v_3)$.
    \item[($\Leftarrow$)] If $s(\beta)=\sigma(\vb v_3)$, then Eq.~\eqref{eq:parallelslope} gives $\vb p'(\beta)\parallel\vb v_3$, and $b_2'(\beta)=0$ by Step 2.
\end{itemize}
If $\vb v_3$ is vertical, $\sigma(\vb v_3)$ is not defined, and we take the right-hand side of Eq.~\eqref{eq:b2zero_slope}, as well as $\sQ_{\rm dir}$, $\sQ_{\rm inv}$, and $\sQ_{\rm any}$, to be false. The left-hand side is then also false for every $\beta>0$, by the argument in ($\Rightarrow$), so Eq.~\eqref{eq:b2zero_slope} still holds.

\emph{Step 4: the range of $s$ on each side of $\bb$.} By Lemma~\ref{lem:slope}, $s$ is continuous and strictly decreasing on $[0,\infty)$, with $s(0)=(1+2r)/\sqrt3$ and $s(\beta)\to0$ as $\beta\to\infty$. Hence $s$ maps the two intervals one-to-one onto
\begin{align}
    s\bigl((0,\bb)\bigr) \;&=\; \Bigl(s(\bb),\ \tfrac{1+2r}{\sqrt3}\Bigr), \label{eq:range-dir}\\
    s\bigl((\bb,\infty)\bigr) \;&=\; \bigl(0,\ s(\bb)\bigr). \label{eq:range-inv}
\end{align}
The end points are excluded because $\beta=0$, $\beta=\bb$, and $\beta=\infty$ are not in the open intervals, and $s$ never reaches $0$.

\pfhead{Direct effect: proof of $\sP_{\rm dir}\Rightarrow\sQ_{\rm dir}$.} We assume $\sP_{\rm dir}$.

\emph{Step 5.} By Theorem~\ref{thm:main}, $b_2'$ has a zero $\beta_{\ast}$ with $0<\beta_{\ast}<\bb$. By Eq.~\eqref{eq:b2zero_slope}, $\sigma(\vb v_3)=s(\beta_{\ast})$. Since $\beta_{\ast}\in(0,\bb)$, Eq.~\eqref{eq:range-dir} gives
\begin{equation*}
    s(\bb) \;<\; \sigma(\vb v_3) \;<\; \frac{1+2r}{\sqrt3},
\end{equation*}
which is $\sQ_{\rm dir}$. Hence $\sP_{\rm dir}\Rightarrow\sQ_{\rm dir}$ is proved.

\pfhead{Direct effect: proof of $\sQ_{\rm dir}\Rightarrow\sP_{\rm dir}$.} We assume $\sQ_{\rm dir}$.

\emph{Step 6.} By Eq.~\eqref{eq:range-dir}, $\sigma(\vb v_3)$ lies in the range of $s$ on $(0,\bb)$, so there is a $\beta_1\in(0,\bb)$ with $s(\beta_1)=\sigma(\vb v_3)$. By Eq.~\eqref{eq:b2zero_slope}, $b_2'(\beta_1)=0$. By Lemma~\ref{lem:critical}, $b_2'$ has at most one zero, so $\beta_1=\beta_{\ast}$ and $0<\beta_{\ast}<\bb$. Since also $\lambda_2\neq\lambda_3$, Theorem~\ref{thm:main} gives the direct effect, which is $\sP_{\rm dir}$. Hence $\sQ_{\rm dir}\Rightarrow\sP_{\rm dir}$ is proved.

Steps 5 and 6 give $\sP_{\rm dir}\Leftrightarrow\sQ_{\rm dir}$, which is Eq.~\eqref{eq:slope-dir}.

\pfhead{Inverse effect: proof of $\sP_{\rm inv}\Rightarrow\sQ_{\rm inv}$.} We assume $\sP_{\rm inv}$.

\emph{Step 7.} By Theorem~\ref{thm:main}, $b_2'$ has a zero $\beta_{\ast}$ with $\beta_{\ast}>\bb$. By Eq.~\eqref{eq:b2zero_slope}, $\sigma(\vb v_3)=s(\beta_{\ast})$. Since $\beta_{\ast}\in(\bb,\infty)$, Eq.~\eqref{eq:range-inv} gives
\begin{equation*}
    0 \;<\; \sigma(\vb v_3) \;<\; s(\bb),
\end{equation*}
which is $\sQ_{\rm inv}$. Hence $\sP_{\rm inv}\Rightarrow\sQ_{\rm inv}$ is proved.

\pfhead{Inverse effect: proof of $\sQ_{\rm inv}\Rightarrow\sP_{\rm inv}$.} We assume $\sQ_{\rm inv}$.

\emph{Step 8.} By Eq.~\eqref{eq:range-inv}, $\sigma(\vb v_3)$ lies in the range of $s$ on $(\bb,\infty)$, so there is a $\beta_1\in(\bb,\infty)$ with $s(\beta_1)=\sigma(\vb v_3)$. By Eq.~\eqref{eq:b2zero_slope}, $b_2'(\beta_1)=0$. By Lemma~\ref{lem:critical}, $\beta_1=\beta_{\ast}$, so $\beta_{\ast}>\bb$. Since also $\lambda_2\neq\lambda_3$, Theorem~\ref{thm:main} gives the inverse effect, which is $\sP_{\rm inv}$. Hence $\sQ_{\rm inv}\Rightarrow\sP_{\rm inv}$ is proved.

Steps 7 and 8 give $\sP_{\rm inv}\Leftrightarrow\sQ_{\rm inv}$, which is Eq.~\eqref{eq:slope-inv}.

\pfhead{Either effect: proof of $\sP_{\rm any}\Rightarrow\sQ_{\rm any}$.} We assume $\sP_{\rm any}$, i.e., $\sP_{\rm dir}$ or $\sP_{\rm inv}$ holds.

\emph{Step 9.} By Lemma~\ref{lem:slope}, $0<s(\bb)<(1+2r)/\sqrt3$.
\begin{itemize}
    \item If $\sP_{\rm dir}$ holds, Step 5 gives $0<s(\bb)<\sigma(\vb v_3)<(1+2r)/\sqrt3$.
    \item If $\sP_{\rm inv}$ holds, Step 7 gives $0<\sigma(\vb v_3)<s(\bb)<(1+2r)/\sqrt3$.
\end{itemize}
In both cases, $0<\sigma(\vb v_3)<(1+2r)/\sqrt3$ and $\sigma(\vb v_3)\neq s(\bb)$, which is $\sQ_{\rm any}$. Hence $\sP_{\rm any}\Rightarrow\sQ_{\rm any}$ is proved.

\pfhead{Either effect: proof of $\sQ_{\rm any}\Rightarrow\sP_{\rm any}$.} We assume $\sQ_{\rm any}$.

\emph{Step 10.} Since $\sigma(\vb v_3)\neq s(\bb)$, there are two cases.
\begin{itemize}
    \item If $\sigma(\vb v_3)>s(\bb)$, then $s(\bb)<\sigma(\vb v_3)<(1+2r)/\sqrt3$, which is $\sQ_{\rm dir}$, and Step 6 gives the direct effect.
    \item If $\sigma(\vb v_3)<s(\bb)$, then $0<\sigma(\vb v_3)<s(\bb)$, which is $\sQ_{\rm inv}$, and Step 8 gives the inverse effect.
\end{itemize}
In both cases, one of the two effects is present, which is $\sP_{\rm any}$. Hence $\sQ_{\rm any}\Rightarrow\sP_{\rm any}$ is proved.

Steps 9 and 10 give $\sP_{\rm any}\Leftrightarrow\sQ_{\rm any}$, which is Eq.~\eqref{eq:slope-any}. The value $\sigma(\vb v_3)=s(\bb)$ is excluded because, by Eq.~\eqref{eq:b2zero_slope}, it corresponds to $\beta_{\ast}=\bb$, which lies in neither $S_{\rm dir}$ nor $S_{\rm inv}$.

\pfhead{Conclusion.} All three equivalences are proved in both directions. This proves Theorem~\ref{thm:slope}.

\bibliography{threestate_iff}% Produces the bibliography via BibTeX.

\end{document}